%% file: main.tex
\pdfoutput=1
\documentclass[aps,prd,superscriptaddress,nofootinbib,floatfix]{revtex4-2}
\usepackage{amsmath,amssymb}
\usepackage{array}
\usepackage{graphicx}
\makeatletter
\def\@bibstyle{apsrev4-2-inspire}
\makeatother
\usepackage[colorlinks=true,linkcolor=blue,citecolor=blue,urlcolor=blue]{hyperref}

\newcommand{\Dss}{D_s^{*}}
\newcommand{\BcDs}{B_c\to D_s^{*}\ell^+\ell^-}
\newcommand{\qmax}{q^2_{\max}}
\newcommand{\Ceff}[1]{C_{#1}^{\rm eff}}
\newcommand{\GeVsq}{\mathrm{GeV}^2}

\begin{document}
\title{Analysis of the $B_c\to D_s^{*}$ form factors through different observables of $B_c\to D_s^{*}\ell^+\ell^-$}

\author{Qazi Maaz Us Salam}
\email[Corresponding author: ]{qazimaaz92@gmail.com}
\affiliation{Department of Physics, Lahore University of Management Sciences (LUMS), Opposite Sector U, D.H.A,
Lahore 54792, Pakistan}
\affiliation{National Center for Physics, Shahdra Valley Road, Islamabad 44000, Pakistan}
\author{Ishtiaq Ahmed}
\email{ishtiaq.ahmed@ncp.edu.pk}
\affiliation{National Center for Physics, Shahdra Valley Road, Islamabad 44000, Pakistan}
\author{Rizwan Khalid}
\email{rizwan\_khalid@lums.edu.pk}
\affiliation{Department of Physics, Lahore University of Management Sciences (LUMS), Opposite Sector U, D.H.A,
Lahore 54792, Pakistan}

\begin{abstract}
We investigate the rare decay $\BcDs$ ($\ell=\mu,\tau$), which is induced by the quark-level transition $b\to s\ell^+\ell^-$, within the Standard Model and in new-physics scenarios favored by global fits. We use three sets of form factors, obtained in the relativistic quark model, the covariant light-front quark model and the covariant confined quark model, and treat all of them in the same theoretical framework, which includes the NNLO corrections to the effective Wilson coefficients. We compute the branching ratios, the angular observables and the lepton flavor universality ratio $R^{\tau\mu}_{\Dss}$, and compare, for each observable, the difference between the three sets of form factors with the shift caused by new physics. We show that the branching ratios and most angular observables differ strongly between the three sets, whereas $R^{\tau\mu}_{\Dss}$ at high $q^2$ is nearly independent of the form factors and is the most sensitive probe of new physics. In addition, we include the weak-annihilation contribution and the charmonium resonances. Weak annihilation changes the angular observables at low $q^2$ strongly and reduces the sensitivity to new physics, but $R^{\tau\mu}_{\Dss}$ remains the most sensitive observable. A better knowledge of the form factors, the weak-annihilation amplitude and the charmonium contributions would make this decay a precise test of the Standard Model. The $\mu$ mode can be measured with the data samples of the LHCb upgrades, and the $\tau$ mode, including $R^{\tau\mu}_{\Dss}$, when the facilities for it become available at future experiments.
\end{abstract}

\maketitle

\section{Introduction}\label{sec:intro}

Flavor-changing neutral-current (FCNC) transitions $b\to s\ell^+\ell^-$ occur only at loop level in the Standard Model (SM), and the contributions of the light quarks are suppressed by the Glashow-Iliopoulos-Maiani mechanism~\cite{Glashow:1970gm}. They are therefore sensitive probes of physics at scales far above the electroweak scale~\cite{Colangelo:1995jv,Isidori:2010kg,Blake:2016olu}. Over the past decade, the LHCb collaboration has
measured the branching ratios and angular observables of $B\to K^{(*)}\mu^+\mu^-$ and $B_s\to\phi\mu^+\mu^-$ decays
with good precision~\cite{LHCb:2014cxe,LHCb:2016ykl,LHCb:2020lmf,LHCb:2021zwz}. The lepton flavor universality (LFU) ratios $R_{K^{(*)}}$ now agree with the SM~\cite{LHCb:2022qnv,LHCb:2022vje,CMS:2024syx}, but the branching
ratios~\cite{Gubernari:2022hxn,Parrott:2022zte} and the angular observable $P_5'$~\cite{Descotes-Genon:2012isb,LHCb:2013ghj,CMS:2024atz} still show tensions with the SM predictions~\cite{DAlise:2024qmp}. Global analyses describe these tensions by a lepton-flavor-universal shift of the semileptonic Wilson coefficient (WC),
$\delta C_9\simeq -1$~\cite{Alguero:2023jeh,Hurth:2023jwr}. It is not yet clear whether they are due to new physics (NP) or to underestimated hadronic effects~\cite{Jager:2014rwa,Ciuchini:2021smi}, in particular the form factors and the non-local charm-loop contributions~\cite{Khodjamirian:2010vf,Ladisa:2022vmh,Bobeth:2017vxj,Gubernari:2022hxn,Isidori:2024lng}. Decay channels with a different hadronic structure can help to separate the two.

The rare semileptonic decays of the $B_c$ meson, $B_c\to D_s^{(*)}\ell^+\ell^-$, are induced by the same quark-level
FCNC transition $b\to s\ell^+\ell^-$, but both quarks of the $B_c$ meson are heavy. LHCb has already searched for
$B_c^+\to D_s^+\mu^+\mu^-$ and set the limit $f_c/f_u\cdot\mathcal{B}(B_c^+\to D_s^+\mu^+\mu^-)<9.6\times10^{-8}$ at
$95\%$ confidence level~\cite{LHCb:2023lyb}, where $f_c$ and $f_u$ are the fragmentation fractions of the $B_c^+$ and
$B^+$ mesons, and $f_c/f_u=(7.5\pm1.8)\times10^{-3}$~\cite{LHCb:2019tea,LHCb:2023lyb}. With the data of the upgraded
experiment, up to $300\,\mathrm{fb}^{-1}$, LHCb expects to probe down towards the $10^{-9}$ level for such decays, which is the size of $f_c/f_u\cdot\mathcal{B}(B_c\to\Dss\mu^+\mu^-)$ in the SM (Sec.~\ref{sec:sm}), assuming that the sensitivity scales with the luminosity~\cite{LHCb:2023lyb}. On the theory side, $B_c\to\Dss\ell^+\ell^-$ has been studied in quark models~\cite{Geng:2001vy,Faessler:2002ut,Ebert:2010dv,Li:2023mrj,Ivanov:2024iat,Gadaria:2024ani}, in the Bethe-Salpeter approach~\cite{Ju:2013oba}, in QCD sum rules~\cite{Azizi:2008vv,Kiselev:2002vz,Wu:2024dzn} and in perturbative
QCD~\cite{Wang:2014yia,Dey:2026epk}. In addition, several NP analyses~\cite{Ahmed:2011fy,Ahmed:2011sa,Dutta:2019wxo,Maji:2020wer,Mohapatra:2021ynn,Zaki:2023mcw,Mohapatra:2024lmp,Salam:2024nfv} have also been performed. For $B\to K^*$, the form factors are known from lattice QCD at high $q^2$~\cite{Horgan:2013hoa} and from light-cone sum rules at low $q^2$~\cite{Ball:2004rg,Bharucha:2015bzk,Gubernari:2018wyi}, and combined fits of both cover the whole kinematic range with quantified uncertainties~\cite{Bharucha:2015bzk,Gubernari:2018wyi,Gubernari:2023puw,Gao:2024vql}. For $B_c\to\Dss$, however, no lattice calculation of the form factors is available yet; lattice results exist only for the pseudoscalar channel $B_c\to D_s$~\cite{Cooper:2021bkt}. Therefore, all predictions for $\BcDs$ rely on model-dependent form factors, which differ considerably.

\begin{figure*}[t]
\centering
\includegraphics{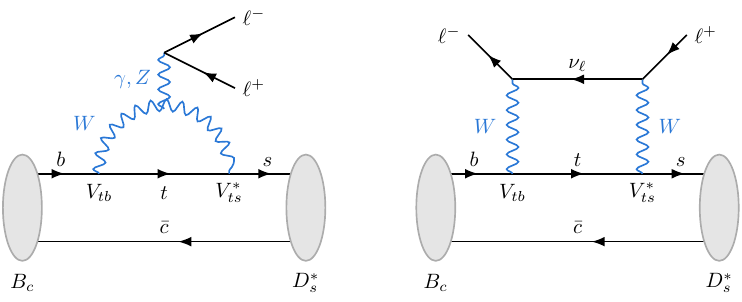}
\caption{Feynman diagrams for the decay $\BcDs$ in the SM: penguin (left) and box (right).}
\label{fig:feynman}
\end{figure*}

In our previous work~\cite{Salam:2024nfv}, we analyzed $B_c\to D_s^{(*)}\ell^+\ell^-$ in the presence of NP using the
form factors of the relativistic quark model~\cite{Ebert:2010dv}. In this work, we study how strongly the SM
predictions and the sensitivity to NP depend on the choice of the form factors. For this purpose, we use three
quark-model calculations that give all seven form factors over the whole kinematic range, namely the relativistic
quark model (RQM) of Ebert, Faustov and Galkin~\cite{Ebert:2010dv}, the covariant light-front quark model (CLFQM) of
Li and Liu~\cite{Li:2023mrj} and the covariant confined quark model (CCQM) of Ivanov
\emph{et al.}~\cite{Ivanov:2024iat}, and we treat them in the same theoretical framework. In this way, the
differences in the WCs, input parameters and conventions between the published predictions are
removed, and only the effect of the form factors remains. For each observable, we compare the variation among the
three models with the shift caused by the NP scenarios favored by the global fits~\cite{Alguero:2023jeh,Alok:2023yzg}. This allows us to identify the observables that are sensitive to NP but hardly depend on the form factors. Conversely, the observables that depend strongly on the form factors but hardly on NP can be used to test the form-factor calculations once data become available. Furthermore, in $B_c$ decays the weak-annihilation amplitude is not suppressed by Cabibbo-Kobayashi-Maskawa (CKM) factors, since $|V_{cb}V_{cs}^*|/|V_{tb}V_{ts}^*|\approx1$, while in $B\to K^{(*)}\ell^+\ell^-$ it is suppressed by the small factor
$|V_{ub}V_{us}^*|/|V_{tb}V_{ts}^*|$~\cite{Ju:2013oba,Aarfi:2026hgi,Aarfi:2026cea}. We therefore include it for all
three form-factor models, estimate the effect of the charmonium resonances, and examine which of our conclusions
remain valid when both are included.

We now give the structure of the rest of this paper. In Sec.~\ref{sec:framework}, we present the theoretical
framework and define the observables. In Sec.~\ref{sec:ff}, we discuss the form factors of the three models. In
Sec.~\ref{sec:inputs}, we give the input parameters and the uncertainties. In Sec.~\ref{sec:sm}, we present the SM
predictions, and in Sec.~\ref{sec:np}, we discuss the sensitivity to NP. In Sec.~\ref{sec:wa}, we discuss weak
annihilation and the charmonium resonances, and in Sec.~\ref{sec:concl}, we summarize our conclusions. The angular
coefficients are given in Appendix~\ref{app:J}, and the predictions in the NP scenarios in Appendix~\ref{app:np}.

\section{Theoretical framework}\label{sec:framework}

In this section, we present the theoretical framework and define the observables.

\subsection{Effective Hamiltonian}

At the quark level, the decay $\BcDs$ is governed by the FCNC transition $b\to s\ell^+\ell^-$. In the SM, this transition does not occur at tree level and proceeds through the one-loop penguin and box diagrams shown in Fig.~\ref{fig:feynman}, while the $\bar c$ quark of the $B_c$ is a spectator. Since the momentum transfer is small compared with the $W$ and top masses, these heavy particles can be integrated out, and the transition is described by the effective Hamiltonian~\cite{Buchalla:1995vs,Blake:2016olu}
\begin{equation}
\mathcal{H}_{\rm eff} = -\frac{4G_F}{\sqrt2}V_{tb}V_{ts}^*\sum_i\left(C_i\mathcal{O}_i + C_i'\mathcal{O}_i'\right)+{\rm h.c.}
\end{equation}
The principal operators used in this work are
\begin{align}
\mathcal{O}_7 &= \frac{e}{16\pi^2}m_b\left(\bar s\sigma_{\mu\nu}P_Rb\right)F^{\mu\nu},\nonumber\\
\mathcal{O}_9 &= \frac{e^2}{16\pi^2}\left(\bar s\gamma_\mu P_Lb\right)\left(\bar\ell\gamma^\mu\ell\right),\nonumber\\
\mathcal{O}_{10} &= \frac{e^2}{16\pi^2}\left(\bar s\gamma_\mu P_Lb\right)\left(\bar\ell\gamma^\mu\gamma_5\ell\right).
\end{align}
The primed operators are obtained by $P_L\leftrightarrow P_R$. The four-quark operators $\mathcal{O}_{1\dots6}$ and
the chromomagnetic operator $\mathcal{O}_8$, which we take in the basis of Ref.~\cite{Chetyrkin:1996vx}, contribute through the effective WCs given below, and $\mathcal{O}_{1,2}$ also through weak annihilation (Sec.~\ref{sec:wa}). In the SM, the
primed coefficients are negligible. We use the next-to-next-to-leading-order (NNLO) values of the WCs
at the scale $\mu_b=4.2$~GeV given in Ref.~\cite{Blake:2016olu} (Table~\ref{tab:inputs}).

\subsection{Effective Wilson coefficients}

The matrix elements of the four-quark operators and of $\mathcal{O}_8$ are absorbed into $q^2$-dependent effective
coefficients. We use
\begin{align}
\Ceff{7}(q^2) &= \Ceff{7} - \frac{\alpha_s}{4\pi}\left[(C_1-6C_2)F_1^{(7)}+\Ceff{8}F_8^{(7)}\right],\label{eq:c7eff}\\
\Ceff{9}(q^2) &= C_9 + Y(q^2)\nonumber\\
&\quad - \frac{\alpha_s}{4\pi}\left[C_1F_1^{(9)}+C_2F_2^{(9)}+\Ceff{8}F_8^{(9)}\right],\label{eq:c9eff}
\end{align}
where the functions $F_i^{(7,9)}$, which give the two-loop matrix elements of $\mathcal{O}_{1,2}$ and $\mathcal{O}_8$~\cite{Asatryan:2001zw,Asatrian:2001de,Greub:2008cy}, depend on $q^2$ (and on $\mu$, $m_b$, $m_c$), and the one-loop function $Y(q^2)$ is
given by~\cite{Altmannshofer:2008dz}
\begin{align}
Y(q^2) &= h(q^2,m_c)\left(\tfrac43C_1+C_2+6C_3+60C_5\right)\nonumber\\
&\quad-\tfrac12h(q^2,m_b)\left(7C_3+\tfrac43C_4+76C_5+\tfrac{64}{3}C_6\right)\nonumber\\
&\quad-\tfrac12h(q^2,0)\left(C_3+\tfrac43C_4+16C_5+\tfrac{64}{3}C_6\right)\nonumber\\
&\quad+\tfrac43C_3+\tfrac{64}{9}C_5+\tfrac{64}{27}C_6,\label{eq:Y}
\end{align}
where, with $x=4m^2/q^2$,
\begin{align}
h(q^2,m)&=-\frac49\left(\ln\frac{m^2}{\mu^2}-\frac23-x\right)-\frac49(2+x)\sqrt{|x-1|}\nonumber\\
&\quad\times\begin{cases}\arctan\frac{1}{\sqrt{x-1}}, & x>1,\\[2pt]
\ln\frac{1+\sqrt{1-x}}{\sqrt x}-\frac{i\pi}{2}, & x<1.\end{cases}
\end{align}
For $F_{1,2}^{(7,9)}$, we use the expansions of Refs.~\cite{Asatryan:2001zw,Asatrian:2001de} at low $q^2$ and those of Ref.~\cite{Greub:2008cy} at high $q^2$; $F_8^{(7,9)}$ are taken from Ref.~\cite{Asatryan:2001zw}. We use the low-$q^2$ expressions for $q^2\le 6\,\GeVsq$ (they were derived for $0.05\le q^2/m_b^2\le0.25$, i.e., up to $5.8\,\GeVsq$) and the high-$q^2$ expressions for $q^2\ge14\,\GeVsq$, and join them linearly in between. This region is dominated by the charmonium resonances. It is excluded from the two $q^2$ bins and enters only the non-resonant branching ratios over the full $q^2$ range.

\subsection{Form factors and transversity amplitudes}\label{sec:amps}

We parametrize the hadronic matrix elements in the basis of Bauer, Stech and Wirbel (BSW)~\cite{Wirbel:1985ji},
extended by the tensor form factors as in Ref.~\cite{Ebert:2010dv}. This defines the vector form factor $V$, the
axial-vector form factors $A_{0,1,2}$ and the tensor form factors $T_{1,2,3}$, which are functions of $q^2$:
\begin{widetext}
\begin{align}
\langle\Dss(k,\epsilon)|\bar s\gamma^\mu b|B_c(p)\rangle &= \frac{2iV(q^2)}{M_{B_c}+M_{\Dss}}\,\epsilon^{\mu\nu\rho\sigma}\epsilon^*_\nu p_\rho k_\sigma,\nonumber\\
\langle\Dss(k,\epsilon)|\bar s\gamma^\mu\gamma_5 b|B_c(p)\rangle &= 2M_{\Dss}A_0(q^2)\frac{\epsilon^*\!\cdot q}{q^2}q^\mu+(M_{B_c}+M_{\Dss})A_1(q^2)\left(\epsilon^{*\mu}-\frac{\epsilon^*\!\cdot q}{q^2}q^\mu\right)\nonumber\\
&\quad-A_2(q^2)\frac{\epsilon^*\!\cdot q}{M_{B_c}+M_{\Dss}}\left(p^\mu+k^\mu-\frac{M_{B_c}^2-M_{\Dss}^2}{q^2}q^\mu\right),\nonumber\\
\langle\Dss(k,\epsilon)|\bar si\sigma^{\mu\nu}q_\nu b|B_c(p)\rangle &= 2iT_1(q^2)\,\epsilon^{\mu\nu\rho\sigma}\epsilon^*_\nu k_\rho p_\sigma,\nonumber\\
\langle\Dss(k,\epsilon)|\bar si\sigma^{\mu\nu}q_\nu\gamma_5 b|B_c(p)\rangle &= T_2(q^2)\left[(M_{B_c}^2-M_{\Dss}^2)\epsilon^{*\mu}-(\epsilon^*\!\cdot q)(p+k)^\mu\right]\nonumber\\
&\quad+T_3(q^2)(\epsilon^*\!\cdot q)\left[q^\mu-\frac{q^2}{M_{B_c}^2-M_{\Dss}^2}(p+k)^\mu\right],
\end{align}
where $p$ and $k$ are the momenta of the $B_c$ and the $\Dss$, $\epsilon$ is the polarization vector of the $\Dss$,
and $q=p-k$ is the momentum of the lepton pair. The form factors satisfy the
exact relations $A_0(0)=A_3(0)$ and $T_1(0)=T_2(0)$, where $2M_{\Dss}A_3=(M_{B_c}+M_{\Dss})A_1-(M_{B_c}-M_{\Dss})A_2$.
The decay amplitude can be written in terms of the transversity amplitudes~\cite{Kruger:1999xa,Altmannshofer:2008dz}
\begin{align}
A_\perp^{L,R} &= N\sqrt{2\lambda}\left[\left(C_9^{\rm eff}+C_9'\right)\mp\left(C_{10}+C_{10}'\right)\right]\frac{V}{M_{B_c}+M_{\Dss}}\nonumber\\
&\quad+N\sqrt{2\lambda}\,\frac{2m_b}{q^2}\left(\Ceff{7}+C_7'\right)T_1,\nonumber\\
A_\parallel^{L,R} &= -N\sqrt2(M_{B_c}^2-M_{\Dss}^2)\left\{\left[\left(C_9^{\rm eff}-C_9'\right)\mp\left(C_{10}-C_{10}'\right)\right]\frac{A_1}{M_{B_c}-M_{\Dss}}\right.\nonumber\\
&\quad\left.+\frac{2m_b}{q^2}\left(\Ceff{7}-C_7'\right)T_2\right\},\nonumber\\
A_0^{L,R} &= -\frac{N}{2M_{\Dss}\sqrt{q^2}}\Big\{\left[\left(C_9^{\rm eff}-C_9'\right)\mp\left(C_{10}-C_{10}'\right)\right]\nonumber\\
&\quad\times\left[(M_{B_c}^2-M_{\Dss}^2-q^2)(M_{B_c}+M_{\Dss})A_1-\frac{\lambda A_2}{M_{B_c}+M_{\Dss}}\right]\nonumber\\
&\quad+2m_b\left(\Ceff{7}-C_7'\right)\left[(M_{B_c}^2+3M_{\Dss}^2-q^2)T_2-\frac{\lambda T_3}{M_{B_c}^2-M_{\Dss}^2}\right]\Big\},\nonumber\\
A_t &= \frac{2N\sqrt\lambda}{\sqrt{q^2}}\left(C_{10}-C_{10}'\right)A_0,
\end{align}
\end{widetext}
where $\lambda=\lambda(M_{B_c}^2,M_{\Dss}^2,q^2)$ is the K\"all\'en function, which vanishes at $\qmax=(M_{B_c}-M_{\Dss})^2=17.32\,\GeVsq$,
$\beta_\ell=\sqrt{1-4m_\ell^2/q^2}$ and
\begin{equation}
N = V_{tb}V_{ts}^*\left[\frac{G_F^2\alpha_{\rm em}^2}{3\cdot2^{10}\pi^5M_{B_c}^3}\,q^2\sqrt\lambda\,\beta_\ell\right]^{1/2}.
\end{equation}

We have also computed the spin-summed squared matrix element directly from the Dirac traces with
\textsc{FeynCalc}~\cite{Mertig:1990an,Shtabovenko:2016sxi,Shtabovenko:2020gxv} and integrated it over the lepton angle. The result agrees with $d\Gamma/dq^2$ obtained from the transversity amplitudes.

\subsection{Observables}\label{sec:obs}

Using the angular coefficients $J_i(q^2)$ given in Appendix~\ref{app:J}, the differential decay rate and the
observables considered in this work are
\begin{align}
\frac{d\Gamma}{dq^2} &= \frac34\left(2J_{1s}+J_{1c}\right)-\frac14\left(2J_{2s}+J_{2c}\right),\\
F_L &= \frac{3J_{1c}-J_{2c}}{4\,d\Gamma/dq^2},\qquad A_{FB}=\frac{3}{4}\frac{J_{6s}}{d\Gamma/dq^2},\\
P_1 &= \frac{J_3}{2J_{2s}},\qquad P_2=\frac{\beta_\ell J_{6s}}{8J_{2s}},\\
P_4' &= \frac{J_4}{\sqrt{-J_{2c}J_{2s}}},\qquad P_5'=\frac{J_5}{2\sqrt{-J_{2c}J_{2s}}}.
\end{align}
Here $F_L$ is the longitudinal polarization fraction of the $\Dss$, $A_{FB}$ is the forward-backward asymmetry of the
leptons, and $P_1$, $P_2$, $P_4'$ and $P_5'$ are the optimized angular observables.
The binned observables are obtained by integrating the numerators and denominators separately over the bin. The
optimized observables $P_i^{(\prime)}$~\cite{Kruger:2005ep,Descotes-Genon:2012isb} were constructed for $B\to K^*$
such that the leading soft form factors cancel at large recoil~\cite{Charles:1998dr,Beneke:2000wa}. Since the
spectator quark in $B_c\to\Dss$ is a charm quark, the corresponding symmetry relations are not expected to hold, and
the cancellation of the form factors has to be tested explicitly, which is one of the aims of this work. In $B\to K^*\ell^+\ell^-$, the forward-backward asymmetry has long been regarded as a precision test of the SM~\cite{Ali:1999mm}. We use the convention for the lepton angle of Ref.~\cite{Altmannshofer:2008dz}, in which $A_{FB}$ in the SM is positive below its zero crossing and negative above it, as in Ref.~\cite{Li:2023mrj}. In Ref.~\cite{Ebert:2010dv} and in the LHCb convention for $B^0\to K^{*0}\mu^+\mu^-$~\cite{LHCb:2013zuf}, $A_{FB}$ has the opposite sign. We also give the zero crossing $q_0^2$ of the forward-backward asymmetry, defined by $A_{FB}(q_0^2)=0$, which does not depend on this sign convention. Finally, we consider the ratios
\begin{align}
R^{\tau\mu}_{\Dss} &= \frac{\int_{15\,\GeVsq}^{\qmax}dq^2\,d\mathcal{B}(B_c\to\Dss\tau^+\tau^-)/dq^2}{\int_{15\,\GeVsq}^{\qmax}dq^2\,d\mathcal{B}(B_c\to\Dss\mu^+\mu^-)/dq^2},\\
R^{\mu}_{\rm low/high} &= \frac{\mathcal{B}(B_c\to\Dss\mu^+\mu^-)_{[1.1,6]}}{\mathcal{B}(B_c\to\Dss\mu^+\mu^-)_{[15,\qmax]}},
\end{align}
in which the CKM factor, the $B_c$ lifetime and, to a large extent, the overall normalization of the form factors
cancel. The ratio of the $\tau$ and $\mu$ modes is, of course, a standard test of lepton flavor universality.

\section{Form factors}\label{sec:ff}

In this section, we describe the three sets of form factors and compare them.

\begin{table}[t]
\caption{$B_c\to\Dss$ form factors at $q^2=0$ and $q^2=\qmax$ (for the CCQM, converted to the BSW basis).}
\label{tab:ff}
\begin{ruledtabular}
\begin{tabular}{lcccccc}
 & \multicolumn{2}{c}{RQM~\cite{Ebert:2010dv}} & \multicolumn{2}{c}{CLFQM~\cite{Li:2023mrj}} & \multicolumn{2}{c}{CCQM~\cite{Ivanov:2024iat}}\\
 & $F(0)$ & $F(\qmax)$ & $F(0)$ & $F(\qmax)$ & $F(0)$ & $F(\qmax)$\\
\hline
\input{tables/ff.tex}
\end{tabular}
\end{ruledtabular}
\end{table}

\begin{table}[t]
\caption{Parameters of the form factors of the three models.}
\label{tab:ffpar}
\begin{ruledtabular}
\begin{tabular}{llccccccc}
 & & $V$ & $A_0$ & $A_1$ & $A_2$ & $T_1$ & $T_2$ & $T_3$\\
\hline
RQM~\cite{Ebert:2010dv} & $\sigma_1$ & $2.133$ & $1.561$ & $2.479$ & $2.833$ & $1.540$ & $2.577$ & $2.783$\\
 & $\sigma_2$ & $1.183$ & $0.192$ & $1.686$ & $2.167$ & $0.248$ & $1.859$ & $2.170$\\
\hline
CLFQM~\cite{Li:2023mrj} & $a_1$ & $-7.909$ & $-6.790$ & $-0.721$ & $-4.942$ & $-8.821$ & $3.067$ & $-4.985$\\
 & $a_2$ & $15.667$ & $9.427$ & $-4.299$ & $5.168$ & $19.272$ & $-9.950$ & $4.566$\\
 & $M_{\rm pole}$ [GeV] & $5.415$ & $5.367$ & $5.829$ & $5.829$ & $5.415$ & $5.829$ & $5.829$\\
\hline
\rule{0pt}{2.6ex} & & $V$ & $A_0^{\rm CC}$ & $A_+$ & $A_-$ & $g$ & $a_0$ & $a_+$\\
\hline
CCQM~\cite{Ivanov:2024iat} & $F(0)$ & $0.284$ & $0.367$ & $0.191$ & $-0.294$ & $0.181$ & $0.181$ & $0.181$\\
 & $a$ & $2.327$ & $1.444$ & $2.116$ & $2.347$ & $2.397$ & $1.527$ & $2.111$\\
 & $b$ & $1.347$ & $0.179$ & $1.049$ & $1.388$ & $1.464$ & $0.295$ & $1.057$\\
\end{tabular}
\end{ruledtabular}
\end{table}

\begin{figure*}[t]
\centering
\includegraphics[width=0.92\textwidth]{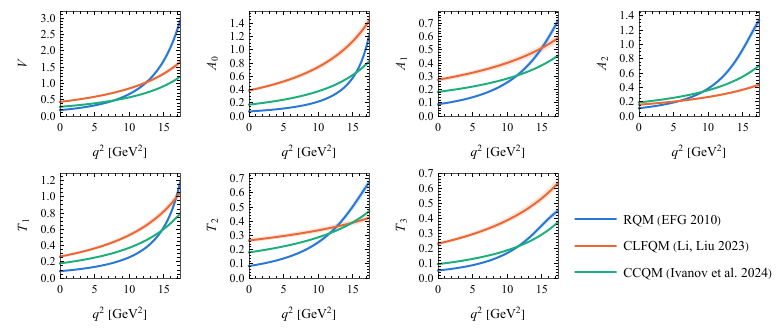}
\caption{The $B_c\to\Dss$ form factors in the three models.}
\label{fig:ff}
\end{figure*}

\subsection{Relativistic quark model}

Ebert, Faustov and Galkin~\cite{Ebert:2010dv} computed the form factors in the relativistic quark model based on the
quasipotential approach. Their results are well described by
\begin{align}
F(q^2) &= \frac{F(0)}{\left(1-q^2/M_{\rm pole}^2\right)\left(1-\sigma_1 q^2/M_{B_s^*}^2+\sigma_2q^4/M_{B_s^*}^4\right)},\qquad F=V,A_0,T_1,\label{eq:efg1}\\
F(q^2) &= \frac{F(0)}{1-\sigma_1 q^2/M_{B_s^*}^2+\sigma_2q^4/M_{B_s^*}^4},\qquad F=A_1,A_2,T_2,T_3,\label{eq:efg2}
\end{align}
where the pole mass is $M_{\rm pole}=M_{B_s^*}$ for $V$ and $T_1$ and $M_{\rm pole}=M_{B_s}$ for $A_0$. The values
of $F(0)$, $\sigma_1$ and $\sigma_2$ are taken from Table II of Ref.~\cite{Ebert:2010dv} and are listed in
Tables~\ref{tab:ff} and~\ref{tab:ffpar}.

\subsection{Covariant light-front quark model}

Li and Liu~\cite{Li:2023mrj} computed the form factors in the covariant light-front approach with numerical meson
wave functions from the modified Godfrey-Isgur model. The results in the space-like region were extrapolated with a $z$ expansion. We use the standard Bourrely-Caprini-Lellouch form with $N=3$~\cite{Bourrely:2008za},
\begin{align}
F(q^2) &= \frac{F(0)}{1-q^2/M^2_{\rm pole}}\Big\{1+a_1\left[\Delta z-\tfrac13\Delta(z^3)\right]\nonumber\\
&\qquad\qquad+a_2\left[\Delta(z^2)+\tfrac23\Delta(z^3)\right]\Big\},\label{eq:clf}\\
z(q^2) &= \frac{\sqrt{t_+-q^2}-\sqrt{t_+-t_0}}{\sqrt{t_+-q^2}+\sqrt{t_+-t_0}},
\end{align}
with $t_\pm=(M_{B_c}\pm M_{\Dss})^2$, $t_0=t_+(1-\sqrt{1-t_-/t_+})$ and $\Delta(z^n)=z^n(q^2)-z^n(0)$. The values of
$F(0)$, $a_1$, $a_2$ and $M_{\rm pole}$ are taken from Table IV of Ref.~\cite{Li:2023mrj} and are listed in
Tables~\ref{tab:ff} and~\ref{tab:ffpar}. With these values, this form reproduces all seven values of $F(\qmax)$
given in Ref.~\cite{Li:2023mrj}.

\subsection{Covariant confined quark model}

The CCQM~\cite{Branz:2009cd,Ivanov:2011aa} extends the relativistic constituent quark model~\cite{Ivanov:1999ic} by
including infrared confinement. The earlier model was used for the semileptonic and nonleptonic decays of the $B_c$
meson~\cite{Ivanov:2000aj,Ivanov:2006ni}, and the CCQM for the decays $B_c\to(J/\psi,\eta_c)\tau\nu$~\cite{Tran:2018kuv}
and for the rare decays $B_s\to\ell^+\ell^-\gamma$~\cite{Dubnicka:2018gqg}. Ivanov \emph{et al.}~\cite{Ivanov:2024iat}
computed the $B_c\to\Dss$ form factors in the CCQM, with the model parameters fixed by a global
fit~\cite{Ivanov:2015tru,Ivanov:2019nqd}. They use the basis
\begin{align}
&\langle\Dss|\bar s\gamma^\mu(1-\gamma_5)b|B_c\rangle\nonumber\\
&\ = \frac{\epsilon^*_\nu}{M_{B_c}+M_{\Dss}}\big[-g^{\mu\nu}P\cdot q\,A_0^{\rm CC}+P^\mu P^\nu A_+\nonumber\\
&\qquad+q^\mu P^\nu A_-+i\varepsilon^{\mu\nu\alpha\beta}P_\alpha q_\beta V\big],\nonumber\\
&\langle\Dss|\bar s\sigma^{\mu\nu}q_\nu(1+\gamma_5)b|B_c\rangle\nonumber\\
&\ = \epsilon^*_\nu\Big[-\Big(g^{\mu\nu}-\frac{q^\mu q^\nu}{q^2}\Big)P\cdot q\,a_0\nonumber\\
&\qquad+\Big(P^\mu P^\nu-\frac{q^\mu P^\nu P\cdot q}{q^2}\Big)a_++i\varepsilon^{\mu\nu\alpha\beta}P_\alpha q_\beta\,g\Big],
\end{align}
with $P=p+k$, and each form factor is parametrized as $F(q^2)=F(0)/[1-a\,\hat s+b\,\hat s^2]$,
$\hat s=q^2/M_{B_c}^2$. These form factors are related to the BSW basis by~\cite{Ivanov:2024iat}
\begin{align}
V&=V,\quad A_1=\frac{M_{B_c}-M_{\Dss}}{M_{B_c}+M_{\Dss}}A_0^{\rm CC},\quad A_2=A_+,\nonumber\\
A_0&=A_3-\frac{q^2}{2M_{\Dss}(M_{B_c}+M_{\Dss})}A_-,\quad T_1=g,\quad T_2=a_0,\nonumber\\
T_3&=\frac{M_{B_c}^2-M_{\Dss}^2}{q^2}\left(a_+-a_0\right).
\end{align}
The central values of $F(0)$, $a$ and $b$ given in Table III of Ref.~\cite{Ivanov:2024iat} are listed in
Table~\ref{tab:ffpar}. They satisfy $g(0)=a_0(0)=a_+(0)$, which guarantees $T_1(0)=T_2(0)$ and a finite $T_3(0)$.

\begin{table*}[t]
\caption{Input parameters.}
\label{tab:inputs}
\begin{ruledtabular}
\begin{tabular}{llllll}
$G_F$ & $1.1663785\times10^{-5}$~GeV$^{-2}$ & $\alpha_{\rm em}(\mu_b)$ & $1/133$ & $|V_{tb}V_{ts}^*|$ & $0.04113^{+0.00079}_{-0.00068}$\\
$\tau_{B_c}$ & $0.510\pm0.009$~ps & $M_{B_c}$ & $6.27447$~GeV & $M_{\Dss}$ & $2.1122$~GeV\\
$M_{B_s}$ & $5.36693$~GeV & $M_{B_s^*}$ & $5.4154$~GeV & $\bar m_b(\bar m_b)$ & $4.186$~GeV\\
$m_b^{\rm pole}$ & $4.8$~GeV & $m_c^{\rm pole}$ & $1.4$~GeV & $\alpha_s(M_Z)$ & $0.1180$\\
$\mu_b$ & $4.2^{+0.8}_{-2.2}$~GeV & $\alpha_s(\mu_b)$ & $0.223$ & & \\
\hline
$C_1$ & $-0.294$ & $C_2$ & $1.017$ & $C_3$ & $-0.0059$\\
$C_4$ & $-0.087$ & $C_5$ & $0.0004$ & $C_6$ & $0.0011$\\
$\Ceff{7}$ & $-0.2957$ & $\Ceff{8}$ & $-0.1630$ & $C_9$ & $4.114$\\
$C_{10}$ & $-4.193$ & & & & \\
\hline
$V$ & $m_V$ [GeV] & $\Gamma_V$ [MeV] & $\Gamma(V\to e^+e^-)$ [keV] & & \\
$J/\psi$ & $3.0969$ & $0.0926$ & $5.53$ & & \\
$\psi(2S)$ & $3.6861$ & $0.293$ & $2.33$ & & \\
$\psi(3770)$ & $3.7737$ & $27.2$ & $0.262$ & & \\
$\psi(4040)$ & $4.040$ & $84$ & $0.86$ & & \\
$\psi(4160)$ & $4.191$ & $69$ & $0.48$ & & \\
$\psi(4415)$ & $4.415$ & $110$ & $0.35$ & & \\
\end{tabular}
\end{ruledtabular}
\end{table*}

\subsection{Comparison of the form factors}

We compare the form factors of the three models in Table~\ref{tab:ff} and Fig.~\ref{fig:ff}, using the
parametrizations given above. The bands in Fig.~\ref{fig:ff} show the $1\sigma$ uncertainties a detailed description of which is found in  Sec.~\ref{sec:inputs}. At $q^2=0$, the CLFQM values of $V$, $A_{1,2}$ and $T_{1,2,3}$ are $1.4$ to $4.5$ times larger
than the RQM ones, typically about three times, and the CCQM values lie in between, except for $A_2$, which is largest
in the CCQM. The RQM form factors, on the other hand, rise much more steeply with $q^2$: in the RQM, $V(\qmax)$ is $16$ times larger than $V(0)$, but only $3.8$ and $4.2$ times larger in the CLFQM and CCQM. These differences in normalization and $q^2$ dependence affect the observables in different ways, as we discuss in Sec.~\ref{sec:sm}.

\section{Input parameters and uncertainties}\label{sec:inputs}

The input parameters are listed in Table~\ref{tab:inputs}. The meson masses, $G_F$, $\tau_{B_c}$,
$\bar m_b(\bar m_b)$ and $\alpha_s(M_Z)$ are taken from Ref.~\cite{ParticleDataGroup:2026mpi}, and
$|V_{tb}V_{ts}^*|=|V_{tb}||V_{ts}|$ from the global CKM fit of the
same reference. For $\alpha_{\rm em}(\mu_b)$, we use the value of 
Refs.~\cite{Bobeth:2003at,Bobeth:2011nj}. The WCs are the NNLO 
values at $\mu_b=4.2$~GeV of Ref.~\cite{Blake:2016olu}. The pole 
masses $m_{b,c}$ of Ref.~\cite{Greub:2008cy} enter only the loop 
functions $h$ and $F_i^{(7,9)}$, while the dipole coefficient is 
multiplied by the $\overline{\rm MS}$ mass $\bar m_b(\mu_b)$, 
evaluated at the same scale as the WCs, as in 
Ref.~\cite{Altmannshofer:2008dz}. Both $\bar m_b(\mu_b)$ and 
$\alpha_s(\mu_b)$ are obtained with two-loop running.

We consider three sources of uncertainty, from the form factors, 
from the input parameters and from the renormalization scale. For 
the form factors
of the CCQM, we use the uncertainties of $F(0)$, $a$ and $b$ given 
in Ref.~\cite{Ivanov:2024iat}, together with their covariance 
matrix (Table
XIII of Ref.~\cite{Ivanov:2024iat}). References~\cite{Ebert:2010dv} and \cite{Li:2023mrj} do not 
give uncertainties for the $B_c\to\Dss$ form factors. For these, 
we assign to
each $F(0)$ an uncertainty of $5\%$, the value used for the RQM 
form factors in Refs.~\cite{Dutta:2019wxo,Salam:2024nfv}, and keep 
the shape
parameters of both models fixed.

For the parametric uncertainty, we vary $|V_{tb}V_{ts}^*|$ and $\tau_{B_c}$ within their uncertainties given in
Table~\ref{tab:inputs}. We also vary $m_c/m_b$ between $0.25$ and $0.33$~\cite{Asatryan:2001zw,Altmannshofer:2008dz} and the scale between
$\mu_b=2.0$ and $5.0$~GeV, with the corresponding WCs of Ref.~\cite{Blake:2016olu}, and take in each case the larger deviation from the central
value. These are added in quadrature to the uncertainties from the form factors, $|V_{tb}V_{ts}^*|$ and $\tau_{B_c}$. These uncertainties within
each model do not include the differences between the models, which are treated separately.

\section{Standard Model predictions}\label{sec:sm}

In this section, we present the SM predictions for the penguin amplitude and the box diagram. This is the part of the $B_c\to\Dss$ amplitude that depends on the form factors. We give the non-resonant predictions for the whole $q^2$ range, for comparison with the literature, and binned results for $q^2\in[1.1,6]$~GeV$^2$ (low $q^2$) and $q^2\in[15,\qmax]$~GeV$^2$ (high $q^2$), which avoids
the $J/\psi$ and $\psi(2S)$ resonances.
The weak-annihilation amplitude and the charmonium resonances are studied separately in Sec.~\ref{sec:wa}.

\begin{figure*}[t]
\centering
\includegraphics[width=0.92\textwidth]{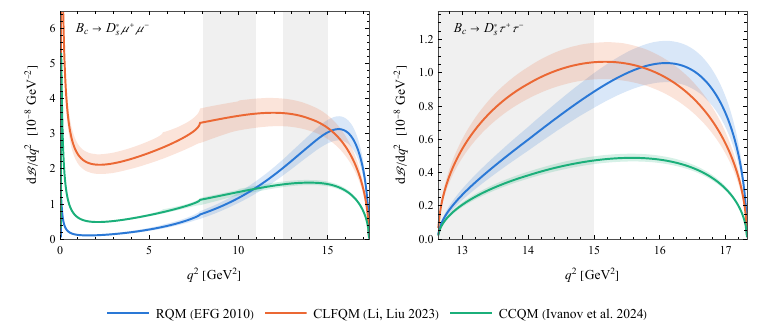}
\caption{Differential branching ratios of $B_c\to\Dss\mu^+\mu^-$ (left) and $B_c\to\Dss\tau^+\tau^-$ (right).}
\label{fig:dbr}
\end{figure*}

\subsection{Branching ratios}

\begin{table*}[t]
\caption{SM predictions for the non-resonant branching ratios (in units of $10^{-8}$).}
\label{tab:br}
\begin{ruledtabular}
\begin{tabular}{lcccc}
 & RQM & CLFQM & CCQM & max/min\\
\hline
\input{tables/br.tex}
\end{tabular}
\end{ruledtabular}
\end{table*}

\begin{table}[t]
\caption{Comparison with other predictions for the non-resonant branching ratios (in units of $10^{-8}$).}
\label{tab:lit}
\begin{ruledtabular}
\begin{tabular}{lcc}
 & $\mathcal{B}(\Dss\mu^+\mu^-)$ & $\mathcal{B}(\Dss\tau^+\tau^-)$\\
\hline
This work, RQM form factors & $20.7\pm2.4$ & $3.4\pm0.4$\\
This work, CLFQM form factors & $51.2\pm5.8$ & $3.9\pm0.4$\\
This work, CCQM form factors & $19.1\pm0.9$ & $1.8\pm0.1$\\
\hline
RQM~\cite{Ebert:2010dv} & $21.2$ & $3.5$\\
RCQM~\cite{Faessler:2002ut} & $17.6$ & $2.2$\\
LFQM~\cite{Geng:2001vy} & $40.9$ & $5.1$\\
CQM~\cite{Geng:2001vy} & $28.1$ & $4.1$\\
QCDSR~\cite{Azizi:2008vv} & $29.9\pm5.0$ & $2.05\pm0.76$\\
pQCD~\cite{Wang:2014yia} & $44.0$ & $5.2$\\
CCQM~\cite{Ivanov:2024iat} & $19.13\pm0.70$ & $1.73\pm0.08$\\
\end{tabular}
\end{ruledtabular}
\end{table}

The differential branching ratios are shown in Fig.~\ref{fig:dbr}, and the integrated values are given in
Table~\ref{tab:br}. The bands in this figure and in Figs.~\ref{fig:ang} and \ref{fig:tau} include the form-factor,
parametric and scale uncertainties, and the shaded vertical regions show the charmonium windows
$8<q^2<11\,\GeVsq$ and $12.5<q^2<15\,\GeVsq$. The last column of Table~\ref{tab:br} gives the ratio of the largest to the smallest central value. The
results follow directly from the form factors of Sec.~\ref{sec:ff}. At low $q^2$, where the rate is determined by the
form factors near maximum recoil, the CLFQM gives
$\mathcal{B}(B_c\to\Dss\mu^+\mu^-)_{[1.1,6]}=(11.3\pm1.5)\times10^{-8}$, twelve times the RQM value
$(0.94\pm0.17)\times10^{-8}$, and the CCQM gives $(2.88\pm0.15)\times10^{-8}$. At high $q^2$, the steep rise of the
RQM form factors compensates their small values at $q^2=0$, and the spread decreases to a factor of $2.2$, with the
smallest rate now from the CCQM. The same factor of $2.2$ is found for the $\tau$ mode. Therefore, the shape of the
spectrum is very different in the three models: the RQM spectrum is dominated by high $q^2$, while the CLFQM gives a
nearly flat distribution. These differences are much larger than the uncertainties within each model, so the
uncertainty usually quoted for a single model does not cover the differences between the models.

Table~\ref{tab:lit} compares our results with other predictions, obtained in the relativistic constituent quark model (RCQM), the light-front quark model (LFQM), the constituent quark model (CQM), QCD sum rules (QCDSR) and perturbative QCD (pQCD), which use different inputs and WCs. With the RQM
form factors, our value is close to that of Ref.~\cite{Ebert:2010dv}. The values of Ref.~\cite{Ivanov:2024iat}
exclude the charmonium windows and are therefore not directly comparable with ours. The published values in Table~\ref{tab:lit} spread about as much as our three models alone, which indicates that the spread is caused by the form factors rather than by the treatment of the short-distance part. All these predictions are of the order of $10^{-7}$, far below the present experimental sensitivity. So far, LHCb has searched only for the pseudoscalar mode~\cite{LHCb:2023lyb}, and its limit corresponds to
$\mathcal{B}(B_c^+\to D_s^+\mu^+\mu^-)\lesssim1.3\times10^{-5}$ for $f_c/f_u\approx7.5\times10^{-3}$, about two orders
of magnitude above the SM expectation~\cite{Ebert:2010dv}. The observation of $B_c\to D_s^{(*)}\mu^+\mu^-$ will therefore not be possible before the LHCb Upgrade II~\cite{LHCb:2018roe}.

\subsection{Angular observables and ratios}

\begin{figure*}[t]
\centering
\includegraphics[width=0.92\textwidth]{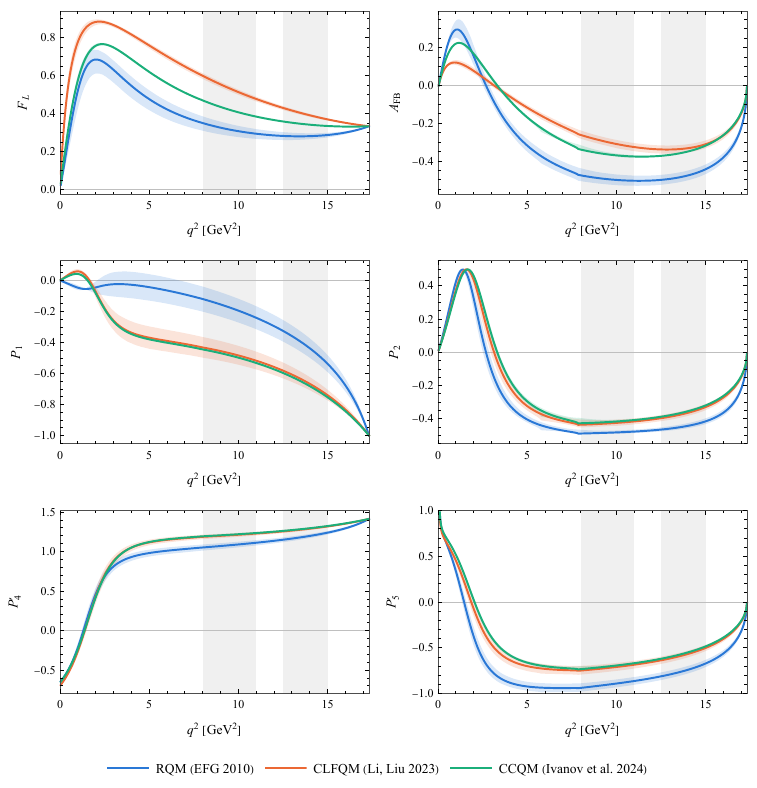}
\caption{$F_L$, $A_{FB}$, $P_1$, $P_2$, $P_4'$ and $P_5'$ of $B_c\to\Dss\mu^+\mu^-$.}
\label{fig:ang}
\end{figure*}

\begin{table*}[t]
\caption{SM predictions for the binned angular observables and ratios (bins in GeV$^2$).}
\label{tab:ang}
\begin{ruledtabular}
\begin{tabular}{lcccc}
 & RQM & CLFQM & CCQM & max$-$min\\
\hline
\input{tables/ang.tex}
\end{tabular}
\end{ruledtabular}
\end{table*}

The angular observables are shown in Fig.~\ref{fig:ang} and Table~\ref{tab:ang}, where the last column gives the
difference between the largest and the smallest central value. From this spread, compared with the size of the
observables and with the uncertainties within each model, the observables are categorized into three groups by
their dependence on the form factors.

The first group is strongly model dependent. The low-$q^2$ observables $\langle F_L\rangle$, $\langle A_{FB}\rangle$,
$\langle P_1\rangle$, $\langle P_2\rangle$ and $\langle P_5'\rangle$ differ between the models by much more than the uncertainties within each model: $\langle F_L\rangle_{[1.1,6]}$ ranges from $0.53$ to $0.81$, and $\langle P_5'\rangle_{[1.1,6]}$ from $-0.77$ to $-0.41$. In particular, $P_5'$ does not show the cancellation of the
form factors known in the decay $B\to K^*$, because the large-recoil symmetry relations do not apply to a transition with a
heavy spectator. The uncertainties of the CCQM are particularly small for these observables, e.g., $\pm0.004$ for
$\langle F_L\rangle_{[1.1,6]}$, because the uncertainties of its form factors given in Ref.~\cite{Ivanov:2024iat} are
fully correlated, so that their ratios hardly change. The largest difference is found for the ratio $R^{\mu}_{\rm low/high}$, which takes the values $0.15$, $2.09$ and $1.02$ in the three models. This variation by a factor of $14$ is caused by the different $q^2$ dependence of the form factors.

The second group is moderately model dependent. The zero crossing $q_0^2$ lies between $2.7$ and $3.3\,\GeVsq$. It is less sensitive to the normalization of the form factors, since it depends only on their ratios. The high-$q^2$ angular observables vary by $0.05$ to $0.16$; for $F_L$, this is partly due to the kinematic limit $F_L(\qmax)=1/3$.

The third group is insensitive to the form factors. The observable $\langle P_4'\rangle_{[1.1,6]}$ has almost the same
central value in all three models, $0.84$ to $0.86$, a closer agreement than the uncertainty within each model
($\pm0.02$ to $\pm0.05$). Moreover, the LFU ratio $R^{\tau\mu}_{\Dss}$ is $0.342\pm0.006$, $0.371\pm0.005$ and $0.343\pm0.005$ in the three models, i.e., it agrees to within $\pm4\%$, although the branching ratios differ by a
factor of $2.2$, because the form factors largely cancel in the ratio.

\begin{figure*}[t]
\centering
\includegraphics[width=0.92\textwidth]{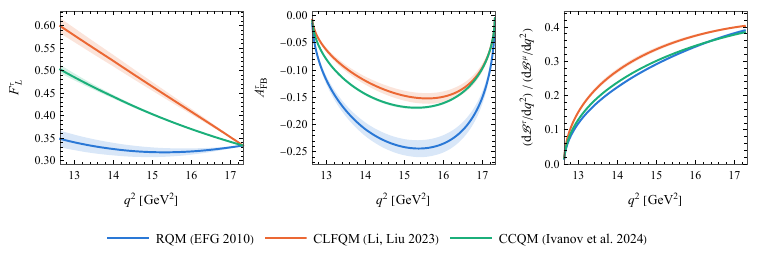}
\caption{$F_L$ (left) and $A_{FB}$ (middle) of $B_c\to\Dss\tau^+\tau^-$, and the ratio of the $\tau$ and $\mu$
differential branching ratios (right).}
\label{fig:tau}
\end{figure*}

The observables of the $\tau$ mode are shown in Fig.~\ref{fig:tau}. The longitudinal polarization fraction
$\langle F_L^\tau\rangle_{[15,\qmax]}$, between $0.32$ and $0.41$, and the asymmetry
$\langle A_{FB}^\tau\rangle_{[15,\qmax]}$, between $-0.22$ and $-0.14$, are moderately model dependent, while the
ratio of the differential rates, shown in the right plot of Fig.~\ref{fig:tau}, is nearly the same for the three
models, as found for $R^{\tau\mu}_{\Dss}$ above.

\section{Sensitivity to new physics}\label{sec:np}

In this section, we compare the shifts caused by NP with the dependence of the observables on the form factors. We
consider three lepton-flavor-universal scenarios favored by global $b\to s\ell^+\ell^-$ fits, as in
Ref.~\cite{Salam:2024nfv}. In these scenarios, NP shifts the WCs by $\delta C_i$ and may also generate the primed
coefficients $C_i'$. In S1, NP changes only $C_9$, the coefficient of the vector lepton current. In S2, it couples only
to left-handed leptons, $\delta C_9=-\delta C_{10}$. In S3, it also contains a right-handed quark current,
$\delta C_9=-C_9'$. The best-fit values and their $1\sigma$ uncertainties are given in Table~\ref{tab:npscen}.

\begin{table}[t]
\caption{New-physics scenarios.}
\label{tab:npscen}
\begin{ruledtabular}
\begin{tabular}{llc}
Scenario & WCs & Best fit and $1\sigma$\\
\hline
S1 & $\delta C_9$ & $-1.17^{+0.17}_{-0.16}$~\cite{Alguero:2023jeh}\rule{0pt}{2.8ex}\\
S2 & $\delta C_9=-\delta C_{10}$ & $-0.50\pm0.12$~\cite{Alok:2023yzg}\\
S3 & $\delta C_9=-C_9'$ & $-0.88\pm0.16$~\cite{Alok:2023yzg}\\
\end{tabular}
\end{ruledtabular}
\end{table}

\begin{figure*}[t]
\centering
\includegraphics[width=0.95\textwidth]{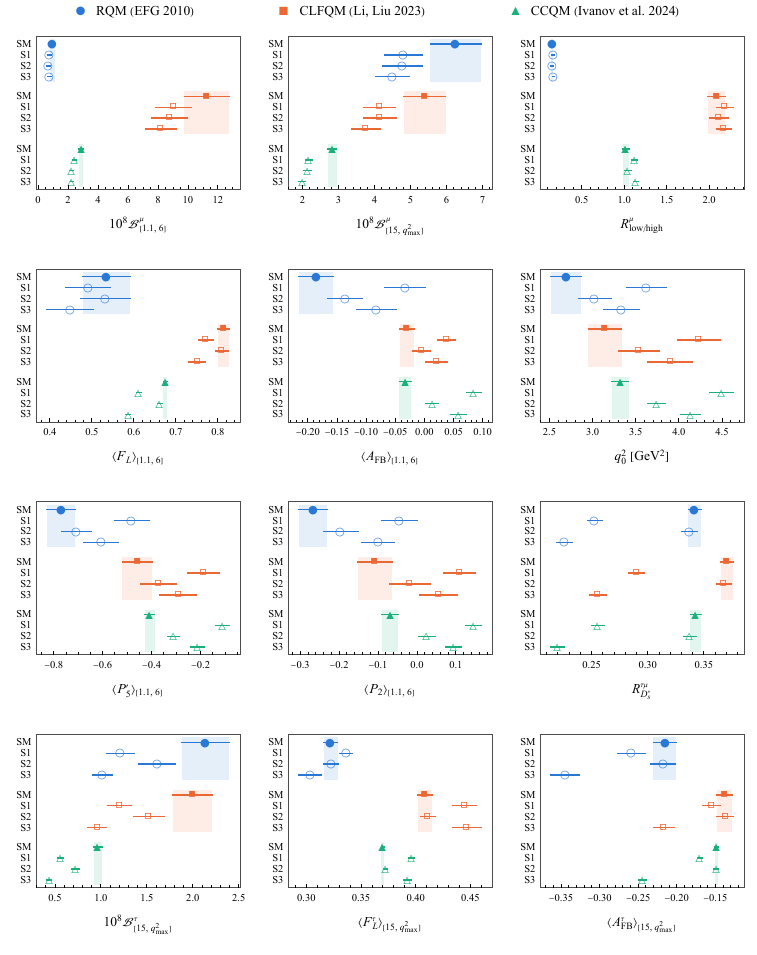}
\caption{Predictions in the SM and in the NP scenarios S1 to S3.}
\label{fig:np}
\end{figure*}

\begin{table*}[t]
\caption{Form-factor model dependence and NP sensitivity of the observables (branching ratios in units of $10^{-8}$).}
\label{tab:summary}
\begin{ruledtabular}
\begin{tabular}{lccccccc}
Observable & $[\min_k x_k,\,\max_k x_k]$ & $\Delta$ & $\bar\sigma$ & $\delta^{(1)}$ (S1) & $\delta^{(2)}$ (S2) & $\delta^{(3)}$ (S3) & $\mathcal{S}$\\
\hline
\input{tables/summary.tex}
\end{tabular}
\end{ruledtabular}
\end{table*}

The results are shown in Fig.~\ref{fig:np} and Table~\ref{tab:np} (Appendix~\ref{app:np}). In Fig.~\ref{fig:np}, the
filled symbols with the shaded band show the SM predictions with their $1\sigma$ uncertainty, and the open symbols the
NP scenarios; the error bars include the form-factor, parametric and scale uncertainties. Each plot shows one
observable, with the RQM, CLFQM and CCQM from top to bottom and, for each model, the SM and the scenarios S1 to S3.
In order to quantify the differences arising here, we use the SM central values $x_k$ and uncertainties $\sigma_k$ of
the RQM, CLFQM and CCQM ($k=1,2,3$) and the central values $x_k^{(j)}$ in the scenarios S1, S2 and S3 ($j=1,2,3$).
For each observable, Table~\ref{tab:summary} gives the range $[\min_k x_k,\max_k x_k]$ of the SM central values, the
half-spread $\Delta$ between the models (inter-model spread), the mean uncertainty $\bar\sigma$ within a model
(intra-model uncertainty), the mean shift $\delta^{(j)}$ in each scenario and the sensitivity ratio $\mathcal{S}$,
defined by
\begin{align}
\Delta&=\tfrac12\left(\max_k x_k-\min_k x_k\right),\qquad \bar\sigma=\tfrac13\sum_k\sigma_k,\nonumber\\
\delta^{(j)}&=\tfrac13\sum_k\left(x_k^{(j)}-x_k\right),\nonumber\\
\mathcal{S}&=\frac{\max_j|\delta^{(j)}|}{\sqrt{\Delta^2+\bar\sigma^2}} .
\end{align}
For the branching ratios and the ratios, these quantities are given in percent: $\Delta$ is divided by the mean of the
$x_k$, and in $\bar\sigma$ and $\delta^{(j)}$ each $\sigma_k$ and $x_k^{(j)}-x_k$ is divided by its own $x_k$ before the
average is taken. The denominator of $\mathcal{S}$ is the total
hadronic uncertainty, i.e., the inter-model spread and the intra-model uncertainty combined. For $\mathcal{S}>1$, the
largest NP shift is larger than this uncertainty, so that a precise measurement of the observable may indicate NP,
while for $\mathcal{S}<1$ the shift is hidden by the hadronic uncertainty. In Fig.~\ref{fig:np}, $\mathcal{S}$
measures how far the open symbols move from the filled ones compared with the distance between the filled symbols of
the three models.

All three scenarios reduce the branching ratios of the muon mode by $17\%$ to $29\%$, but these shifts are smaller
than the spread between the models ($\mathcal{S}<1$). Therefore, the branching ratios alone cannot establish NP in
this channel at present. The situation is similar for $\langle F_L\rangle_{[1.1,6]}$. The low-$q^2$ asymmetries
$\langle A_{FB}\rangle$, $\langle P_2\rangle$ and $\langle P_5'\rangle$ and the zero crossing $q_0^2$ change most strongly in scenario S1, in which $q_0^2$ increases by about $1\,\GeVsq$ and $\langle P_5'\rangle_{[1.1,6]}$ by $0.29$. For $\langle A_{FB}\rangle$ and $\langle P_5'\rangle$, however, the hadronic uncertainty is of similar size, and $\mathcal{S}$ is $1.4$ and $1.5$, while $\langle P_2\rangle$ is somewhat more sensitive ($\mathcal{S}\simeq2.1$). The zero crossing is more sensitive still: the spread between the models is small compared with its shift, which in S1 is about three times its hadronic uncertainty ($\mathcal{S}\simeq3.0$). The observable
$\langle P_4'\rangle_{[1.1,6]}$, whose central value hardly depends on the model, is shifted by $-0.05$ to $-0.07$ in
all three scenarios, which gives $\mathcal{S}\simeq1.8$.

The most sensitive observable is $R^{\tau\mu}_{\Dss}$. It decreases to between $0.25$ and $0.29$ in scenario S1 and to
between $0.22$ and $0.26$ in scenario S3, i.e., by $24\%$ and $34\%$ on average, while its total hadronic uncertainty
is only about $4.4\%$, which gives $\mathcal{S}\simeq7.7$. In Fig.~\ref{fig:np}, the filled symbols of the three
models lie close together, while the open symbols of S1 and S3 lie far outside the SM bands. In scenario S2, $R^{\tau\mu}_{\Dss}$ changes by only $1\%$, so that the ratio also distinguishes between different NP structures. The
forward-backward asymmetry of the $\tau$ mode responds mainly to scenario S3. It decreases by $0.10$ in S3 ($\mathcal{S}\simeq2.6$) but only by $0.03$ in S1, so that it helps to distinguish S3 from S1.

\begin{figure*}[t]
\centering
\includegraphics{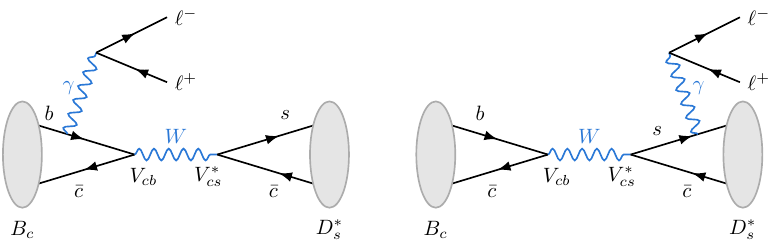}
\caption{Weak-annihilation diagrams for the decay $\BcDs$.}
\label{fig:wafeyn}
\end{figure*}

On the other hand, $R^{\mu}_{\rm low/high}$ changes by at most $10\%$ on average in the NP scenarios, whereas it varies by a factor of $14$ between the form-factor models ($\mathcal{S}\simeq0.1$). Together with the high-$q^2$ observables $\langle F_L\rangle$, $\langle P_1\rangle$ and $\langle P_4'\rangle$, which are almost unaffected by S1 and S2, it provides a test of the form factors that hardly depends on NP. A measurement of the shape of the $q^2$ spectrum would distinguish between the models studied here and could be used to fix the hadronic input before the
NP-sensitive observables are interpreted. These results refer to the penguin amplitude and the box diagram; in Sec.~\ref{sec:wa}, we
show how they change with weak annihilation.

\section{Weak annihilation and charmonium resonances}\label{sec:wa}

\subsection{Weak annihilation}

In $B_c$ decays, the $b$ quark and the spectator $\bar c$ can annihilate into a $W$ boson, which produces the
$s\bar c$ pair of the $\Dss$, while the lepton pair comes from a photon emitted by one of the four quarks. Two of
these diagrams are shown in Fig.~\ref{fig:wafeyn}, where the photon is emitted by the $b$ quark of the $B_c$ (left)
and by the $s$ quark of the $\Dss$ (right); in the other two, it is emitted by one of the $\bar c$ quarks. In
$B\to K^*\ell^+\ell^-$, the corresponding contribution is suppressed by $|V_{ub}V_{us}^*/V_{tb}V_{ts}^*|\approx0.02$. In the $b\to d$ decay $B^+\to\pi^+\ell^+\ell^-$, where weak annihilation is not CKM suppressed, its inclusion improves the description of the measured $q^2$ distribution at low $q^2$~\cite{Ali:2020tjy}. In $B_c$ decays, however, the CKM factor
$V_{cb}V_{cs}^*\simeq-V_{tb}V_{ts}^*$ is of the same size as that of the penguin amplitude, and
the four-quark operators enter in the color-allowed combination $C_1/3+C_2$ of Ref.~\cite{Ju:2013oba}. In the basis of
Ref.~\cite{Chetyrkin:1996vx}, this combination equals $C_2$, for which we use $C_2=1.017$ from
Ref.~\cite{Blake:2016olu}.

\begin{figure*}[t]
\centering
\includegraphics[width=0.67\textwidth]{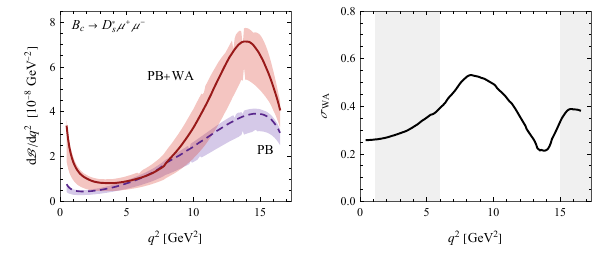}
\caption{Comparison with Ref.~\cite{Ju:2013oba} (left), where the bands are their PB and PB+WA results and the lines are ours, and uncertainty of the WA amplitude (right).}
\label{fig:waunc}
\end{figure*}

Ju \emph{et al.}~\cite{Ju:2013oba} computed this
weak-annihilation (WA) amplitude, i.e., the sum of the four diagrams, in naive factorization with Bethe-Salpeter
wave functions,
\begin{equation}
\mathcal{M}_{\rm ann}=V_{cb}V_{cs}^*\,\frac{i\alpha_{\rm em}}{q^2}\,\frac{G_F}{2\sqrt2\pi}\,C_2\,W^\mu_{\rm ann}\,
\bar\ell\gamma_\mu\ell,
\end{equation}
and parametrized the hadronic tensor by four complex form factors,
\begin{align}
W^\mu_{\rm ann}&=(M_{B_c}-M_{\Dss})\Big[T_1^{\rm ann}M_{B_c}^2\epsilon^{*\mu}+\tfrac12T_2^{\rm ann}(\epsilon^*\!\cdot q)(q+P)^\mu\nonumber\\
&\quad+\tfrac12T_3^{\rm ann}(\epsilon^*\!\cdot q)(P-q)^\mu+\tfrac{i}{2}V^{\rm ann}\varepsilon^{\mu\nu\rho\sigma}\epsilon^*_\nu
q_\rho P_\sigma\Big].
\end{align}
Since the WA amplitude couples only to the vector lepton current, it can be included in the $\Ceff{9}$ terms of the transversity amplitudes, in both the $L$ and $R$ amplitudes, by the replacements
\begin{align}
\Ceff{9}\frac{V}{M_{B_c}+M_{\Dss}}&\to\Ceff{9}\frac{V}{M_{B_c}+M_{\Dss}}+\frac{R_{\rm ann}}2(M_{B_c}-M_{\Dss})V^{\rm ann},\nonumber\\
\Ceff{9}(M_{B_c}+M_{\Dss})A_1&\to\Ceff{9}(M_{B_c}+M_{\Dss})A_1\nonumber\\
&\quad-R_{\rm ann}(M_{B_c}-M_{\Dss})M_{B_c}^2T_1^{\rm ann},\nonumber\\
\Ceff{9}\frac{A_2}{M_{B_c}+M_{\Dss}}&\to\Ceff{9}\frac{A_2}{M_{B_c}+M_{\Dss}}\nonumber\\
&\quad+\frac{R_{\rm ann}}2(M_{B_c}-M_{\Dss})\left(T_2^{\rm ann}+T_3^{\rm ann}\right),
\label{eq:wa}
\end{align}
with $R_{\rm ann}=(V_{cb}V_{cs}^*/V_{tb}V_{ts}^*)\,C_2/q^2$ and $P=p+k$. By CKM unitarity, the ratio of the CKM factors is $-1-V_{ub}V_{us}^*/V_{tb}V_{ts}^*$, and from the global fit of the Wolfenstein parameters~\cite{ParticleDataGroup:2026mpi} we obtain $V_{cb}V_{cs}^*/V_{tb}V_{ts}^*=-0.991-0.019\,i$.

\begin{table*}[t]
\caption{SM predictions with weak annihilation.}
\label{tab:wa}
\begin{ruledtabular}
\begin{tabular}{lccc}
 & RQM & CLFQM & CCQM\\
\hline
\input{tables/wa.tex}
\end{tabular}
\end{ruledtabular}
\end{table*}

As in our previous works on $B_c\to D^*\ell^+\ell^-$~\cite{Aarfi:2026hgi,Aarfi:2026cea}, we take the values of the WA
form factors from Ref.~\cite{Ju:2013oba}, here from its Fig.~5(c,d) for $B_c\to\Dss$. With Eq.~\eqref{eq:wa}, our
differential rate agrees with the one obtained from the helicity amplitudes of Ref.~\cite{Ju:2013oba}.

For the uncertainty of the WA amplitude, we use the error bands of Ref.~\cite{Ju:2013oba} for the differential
branching ratio of $B_c\to\Dss\mu^+\mu^-$ with the penguin and box diagrams only (PB) and with WA added (PB+WA)
(their Fig.~12). These bands come from a $\pm5\%$ variation of the parameters of their Bethe-Salpeter model and are
shown, together with our results for their form factors, in the left plot of Fig.~\ref{fig:waunc}. There, the purple
and red bands are their PB and PB+WA bands, and the dashed and solid lines are our results for the central form
factors. WA increases the rate strongly at low $q^2$, where it comes with the photon propagator $1/q^2$, and at high $q^2$, where the WA form factors become large, while around $7$ to $8\,\GeVsq$ its effect is small. After the part due to the penguin form factors is separated, the bands give an uncertainty of the WA amplitude $\sigma_{\rm WA}(q^2)$ of $31\%$ in $[1.1,6]\,\GeVsq$ and $38\%$ in $[15,\qmax]$ on average (right plot of Fig.~\ref{fig:waunc}), which we add to the uncertainties of Sec.~\ref{sec:inputs}. In this plot, the gray areas mark the two bins. The uncertainty is largest, about $50\%$, around $8\,\GeVsq$, i.e., between the two bins.

\begin{figure*}[t]
\centering
\includegraphics[width=0.92\textwidth]{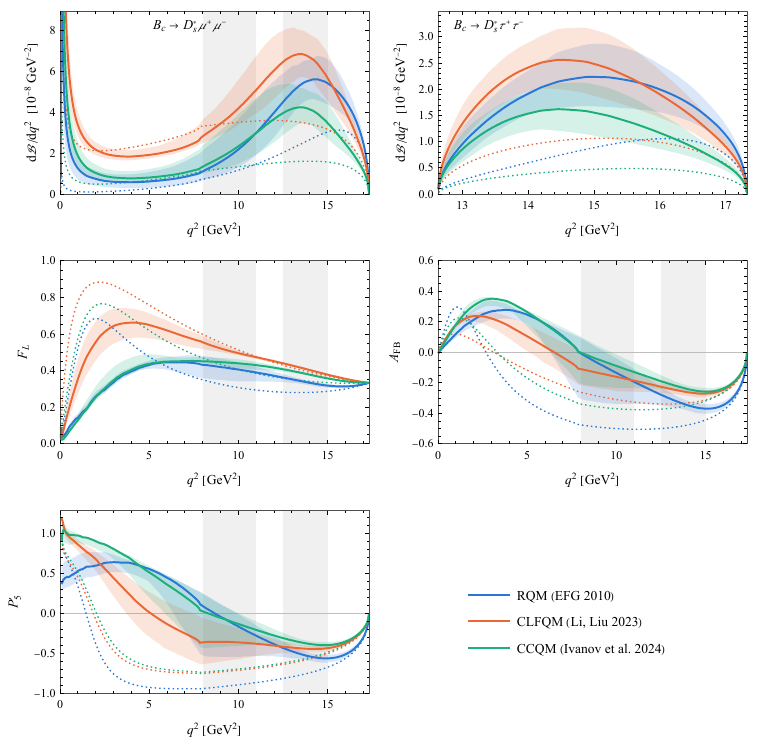}
\caption{Differential branching ratios (top), and $F_L$, $A_{FB}$ and $P_5'$ of the muon mode, with weak annihilation.}
\label{fig:wa}
\end{figure*}

\subsection{Results with weak annihilation}

The results with WA are given in Table~\ref{tab:wa} for all observables and in Fig.~\ref{fig:wa} for those that
change most. The uncertainties in Table~\ref{tab:wa} include the form-factor, parametric and scale uncertainties and the uncertainty of the WA amplitude, and the values without WA (Tables~\ref{tab:br} and \ref{tab:ang}) are given in brackets. In Fig.~\ref{fig:wa}, the lines and bands show the predictions with WA, where the bands include the uncertainty of the WA amplitude, and the thin dotted lines the predictions without WA. At low $q^2$, the WA amplitude is comparable to the penguin amplitude, as also found for $B_c\to\Dss\gamma$~\cite{Ju:2015mns}. With WA, the branching
ratio in $[1.1,6]\,\GeVsq$ increases by a factor of $3.5$ for the RQM and $1.6$ for the CCQM, and decreases by $11\%$
for the CLFQM. Therefore, the spread between the models at low $q^2$ decreases from a factor of $12$ to a factor of
$3$. The angular observables change qualitatively: $\langle A_{FB}\rangle_{[1.1,6]}$ becomes positive (between $0.17$ and $0.29$), its zero moves to $q^2\simeq6.5\,\GeVsq$ for the CLFQM and to about $8\,\GeVsq$, at the edge of the charmonium region, for the other models, and $\langle P_5'\rangle_{[1.1,6]}$ changes sign, from between $-0.77$ and
$-0.41$ to between $+0.35$ and $+0.70$, while $\langle F_L\rangle_{[1.1,6]}$ decreases from between $0.53$ and $0.81$ to between $0.34$ and $0.60$. At high $q^2$, the branching ratios increase by $50\%$ to $80\%$ for $\mu$ and by $90\%$ to $150\%$ for $\tau$, while the angular observables of the muon mode change only little. $R^{\tau\mu}_{\Dss}$ increases from between $0.34$ and $0.37$ to between $0.44$ and $0.47$; the spread between the models stays small, but WA adds an uncertainty of $\pm6.5\%$.

\begin{table*}[t]
\caption{As Table~\ref{tab:summary}, with weak annihilation.}
\label{tab:wasummary}
\begin{ruledtabular}
\begin{tabular}{lccccccc}
Observable & $[\min_k x_k,\,\max_k x_k]$ & $\Delta$ & $\bar\sigma$ & $\delta^{(1)}$ (S1) & $\delta^{(2)}$ (S2) & $\delta^{(3)}$ (S3) & $\mathcal{S}$\\
\hline
\input{tables/wa_summary.tex}
\end{tabular}
\end{ruledtabular}
\end{table*}

\begin{figure*}[t]
\centering
\includegraphics{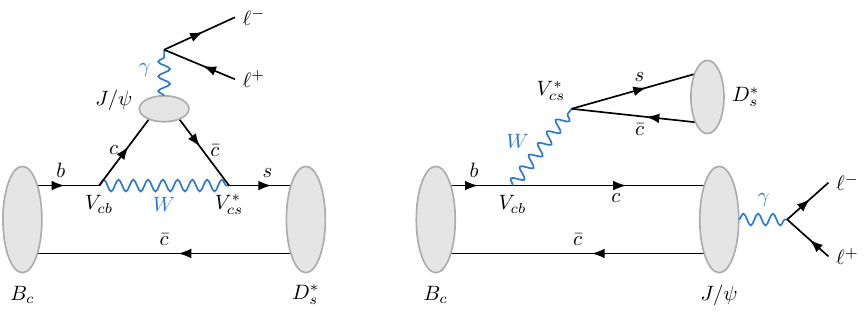}
\caption{Charmonium cascades in the decay $\BcDs$: color suppressed (left) and color favored (right).}
\label{fig:ccfeyn}
\end{figure*}

Table~\ref{tab:wasummary} repeats the NP analysis of Sec.~\ref{sec:np} with WA, where the intra-model uncertainty now
includes the uncertainty of the WA amplitude. WA reduces the relative NP effects: $R^{\tau\mu}_{\Dss}$ is shifted by
$-12\%$ (S1) and $-18\%$ (S3) instead of $-24\%$ and $-34\%$. Together with the additional uncertainty of $\pm6.5\%$
from WA, this reduces its sensitivity ratio from $7.7$ to $2.3$. $R^{\tau\mu}_{\Dss}$ therefore remains the observable
most sensitive to NP, but a better calculation of WA would improve it considerably: for a WA uncertainty of $10\%$
instead of our $38\%$, $\mathcal{S}$ would be $4.3$. The low-$q^2$ angular observables lose most of their sensitivity
($\mathcal{S}\le0.5$), and $R^\mu_{\rm low/high}$ now changes with NP, but with $\mathcal{S}\simeq1$ because of the
large spread between the models.

\subsection{Charmonium resonances}

\begin{figure*}[t]
\centering
\includegraphics[width=0.92\textwidth]{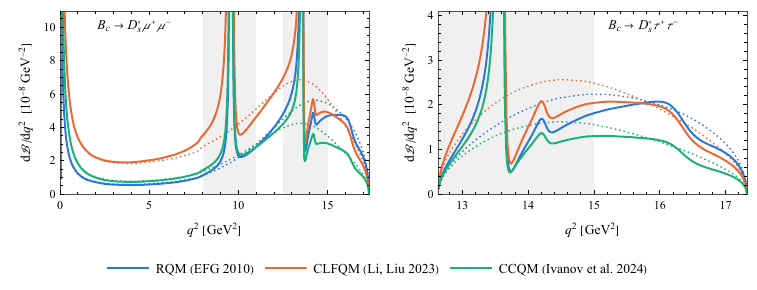}
\caption{Differential branching ratios with weak annihilation, with (lines) and without (dotted) the charmonium resonances.}
\label{fig:res}
\end{figure*}

\begin{table*}[t]
\caption{Predictions in the SM and in the NP scenarios S1 to S3.}
\label{tab:np}
\begin{ruledtabular}
\begin{tabular}{llccc}
Observable & Scenario & RQM & CLFQM & CCQM\\
\hline
\input{tables/np.tex}
\end{tabular}
\end{ruledtabular}
\end{table*}

In order to estimate the effect of the
charmonium resonances, we follow Refs.~\cite{Ali:1991is,Kruger:1996cv,Aarfi:2026hgi} and add to $\Ceff{9}$
\begin{align}
Y_{\rm res}(q^2)&=-\kappa\,e^{i\delta}\frac{3\pi}{\alpha_{\rm em}^2}\Big(\tfrac43C_1+C_2+6C_3+60C_5\Big)\nonumber\\
&\quad\times\sum_V\frac{m_V\Gamma(V\to e^+e^-)}{q^2-m_V^2+im_V\Gamma_V},
\label{eq:res}
\end{align}
where the sum runs over the vector charmonium states $J/\psi$, $\psi(2S)$, $\psi(3770)$, $\psi(4040)$, $\psi(4160)$
and $\psi(4415)$, with masses $m_V$, total widths $\Gamma_V$ and leptonic widths $\Gamma(V\to e^+e^-)$ from
Ref.~\cite{ParticleDataGroup:2026mpi}, given in Table~\ref{tab:inputs}. Here, $\kappa$ is a correction factor for naive factorization and $\delta$ is a strong phase. For $\kappa=1$ and $\delta=0$, this is the naive factorization
of the color-suppressed cascade $B_c\to\Dss(J/\psi\to\ell^+\ell^-)$, shown in the left plot of Fig.~\ref{fig:ccfeyn},
in which the $J/\psi$ is formed by the $c$ quark of the $b$ decay and the $\bar c$ quark from the $W$.
Figure~\ref{fig:res} shows the differential branching ratios of the $\mu$ and $\tau$ modes with WA, for $\kappa=1$
and $\delta=0$, with the resonances shown by lines and without them by dotted lines. The rate rises sharply at the narrow $J/\psi$ and $\psi(2S)$, whose peaks lie in the gray windows. Just below each peak the resonance raises the rate, and a little above it lowers the rate. The broad $\psi(3770)$ gives a small bump at $q^2\simeq14.2\,\GeVsq$, and the $\psi(4040)$, at $q^2\simeq16.3\,\GeVsq$ inside our high-$q^2$ bin, raises the rate slightly below and lowers it above this value. The $\psi(4160)$ and $\psi(4415)$ lie above $\qmax$ and enter only through their small tails.

In $B_c$ decays, there is also a color-favored cascade, shown in the right plot of Fig.~\ref{fig:ccfeyn}, in which the $\Dss$ is emitted from the $W$ and the $J/\psi$ is formed from the charm quark of the $b$ decay and the spectator $\bar c$. According to Refs.~\cite{Ju:2013oba,Ju:2015mns}, it is larger than the color-suppressed one, and it involves the $B_c\to J/\psi$ form factors~\cite{Ivanov:2006ni,Tran:2018kuv}. At the quark level, it is part of the WA amplitude, which Ref.~\cite{Ju:2013oba} includes only perturbatively. A consistent treatment of WA and of the charmonium contributions is therefore needed, and the results of this section should be taken as an estimate of the size of these effects, which are clearly not negligible in $B_c$ decays.

\section{Conclusions}\label{sec:concl}

In this work, we have studied the rare decay $\BcDs$, which is induced by the quark-level FCNC transition
$b\to s\ell^+\ell^-$, with three sets of form factors obtained in the RQM, the CLFQM and the CCQM. All three sets were
used in the same framework, which includes the NNLO corrections to $\Ceff{7,9}$.

The three models give very different form factors. As a result, the SM branching ratios differ by up to an order of magnitude at low $q^2$, and these differences are much larger than the uncertainty usually quoted for a single model. Unlike in $B\to K^*\ell^+\ell^-$, the optimized observables such as $P_5'$ also depend on the model, with the exception of $P_4'$.

For the penguin amplitude alone, $R^{\tau\mu}_{\Dss}$ is the observable most sensitive to NP. It is nearly the same in
all three models, but changes strongly in the scenarios S1 and S3, much more than its hadronic uncertainty, while it
hardly changes in S2, so that it also distinguishes between different NP structures. The zero crossing of the
forward-backward asymmetry of the muon mode and the forward-backward asymmetry of the $\tau$ mode are also sensitive to NP. On the other hand, $R^{\mu}_{\rm low/high}$ hardly depends on NP but strongly on the model used to compute the form factors, so that a measurement of the $q^2$ spectrum can be used to test the form factors.

The WA amplitude, which is not CKM suppressed in $B_c$ decays, is comparable to the penguin amplitude at low $q^2$ and
remains sizable at high $q^2$. It changes the signs of the forward-backward asymmetry and of $P_5'$ at low $q^2$,
reduces the spread of the branching ratios between the models, and increases the high-$q^2$ rates and
$R^{\tau\mu}_{\Dss}$. With WA and its uncertainty, the NP effects become smaller and the low-$q^2$ angular observables lose most of their sensitivity. $R^{\tau\mu}_{\Dss}$ remains the observable most sensitive to NP, and a better calculation of WA would improve its sensitivity considerably.

The narrow $J/\psi$ and $\psi(2S)$ resonances lie outside our bins, while the broad charmonium states, in particular
the $\psi(4040)$, change the spectrum in the high-$q^2$ bin. The color-favored cascade, which is specific to $B_c$
decays, is not yet included.

The comparison of the three models therefore remains valid for the penguin amplitude, but the predictions for
$\BcDs$ depend to a large extent on the WA and charmonium contributions, which are at present known only from a
single model calculation and from simple estimates. A lattice-QCD calculation of the $B_c\to\Dss$ form factors, as
already available for $B_c\to D_s$~\cite{Cooper:2021bkt}, together with an independent calculation of WA and a
consistent treatment of the $c\bar c$ contributions, would make this channel a precise probe of $b\to s\ell^+\ell^-$
transitions. The muon mode can be measured with the data samples of the LHCb Upgrade II, and the observables of the $\tau$ mode, including $R^{\tau\mu}_{\Dss}$, which is the most sensitive to NP, can be measured when the facilities for the $\tau$
mode become available at future experiments.

\begin{acknowledgments}
Q.~M.~U.~Salam is very thankful to the National Center for Physics (NCP), Islamabad, where he is a hosted researcher,
for its hospitality during his stay while this manuscript was written.
\end{acknowledgments}

\appendix

\section{Angular coefficients}\label{app:J}

Neglecting scalar and tensor operators, the angular distribution is
\begin{equation}
\frac{d^4\Gamma}{dq^2\,d\cos\theta_\ell\,d\cos\theta_D\,d\phi}=\frac{9}{32\pi}\sum_iJ_i(q^2)\,f_i(\theta_\ell,\theta_D,\phi),
\end{equation}
and the angular coefficients are~\cite{Altmannshofer:2008dz}
{\allowdisplaybreaks
\begin{align}
J_{1s} &= \frac{2+\beta_\ell^2}{4}\left[|A_\perp^L|^2+|A_\parallel^L|^2+(L\to R)\right]\nonumber\\
&\quad+\frac{4m_\ell^2}{q^2}{\rm Re}\left(A_\perp^LA_\perp^{R*}+A_\parallel^LA_\parallel^{R*}\right),\nonumber\\
J_{1c} &= |A_0^L|^2+|A_0^R|^2+\frac{4m_\ell^2}{q^2}\left[|A_t|^2+2{\rm Re}\left(A_0^LA_0^{R*}\right)\right],\nonumber\\
J_{2s} &= \frac{\beta_\ell^2}{4}\left[|A_\perp^L|^2+|A_\parallel^L|^2+(L\to R)\right],\nonumber\\
J_{2c} &= -\beta_\ell^2\left[|A_0^L|^2+|A_0^R|^2\right],\nonumber\\
J_3 &= \frac{\beta_\ell^2}{2}\left[|A_\perp^L|^2-|A_\parallel^L|^2+(L\to R)\right],\nonumber\\
J_4 &= \frac{\beta_\ell^2}{\sqrt2}{\rm Re}\left(A_0^LA_\parallel^{L*}+(L\to R)\right),\nonumber\\
J_5 &= \sqrt2\beta_\ell\,{\rm Re}\left(A_0^LA_\perp^{L*}-(L\to R)\right),\nonumber\\
J_{6s} &= 2\beta_\ell\,{\rm Re}\left(A_\parallel^LA_\perp^{L*}-(L\to R)\right).
\end{align}}
These coefficients are written for $\Dss\to D_s\pi$, in analogy with $B\to K^*(\to K\pi)\ell^+\ell^-$. For the
dominant mode $\Dss\to D_s\gamma$~\cite{Tran:2023hrn}, the angular coefficients are different combinations of the same amplitudes and
are given in Ref.~\cite{Zaki:2023mcw}.

\section{Predictions in the new-physics scenarios}\label{app:np}

Table~\ref{tab:np} gives the SM and NP predictions of the three models for selected observables.

\bibliography{refs}

\end{document}

%% file: tables/ff.tex
$V$ & 0.182 & 2.911 & 0.434 & 1.652 & 0.284 & 1.199 \\
$A_0$ & 0.070 & 1.213 & 0.387 & 1.436 & 0.173 & 0.823 \\
$A_1$ & 0.089 & 0.718 & 0.274 & 0.588 & 0.182 & 0.456 \\
$A_2$ & 0.110 & 1.331 & 0.159 & 0.438 & 0.191 & 0.702 \\
$T_1$ & 0.085 & 1.175 & 0.265 & 1.050 & 0.181 & 0.791 \\
$T_2$ & 0.085 & 0.672 & 0.265 & 0.424 & 0.181 & 0.470 \\
$T_3$ & 0.051 & 0.450 & 0.231 & 0.637 & 0.094 & 0.376 \\

%% file: tables/br.tex
$\mathcal{B}(B_c\to D_s^*\mu^+\mu^-)$, full $q^2$ & $20.71\pm2.43$ & $51.18\pm5.76$ & $19.14\pm0.92$ & 2.7 \\
$\mathcal{B}(B_c\to D_s^*\mu^+\mu^-)_{[1.1,\,6]}$ & $0.94\pm0.17$ & $11.25\pm1.49$ & $2.88\pm0.15$ & 12.0 \\
$\mathcal{B}(B_c\to D_s^*\mu^+\mu^-)_{[15,\,q^2_{\max}]}$ & $6.25\pm0.70$ & $5.39\pm0.58$ & $2.82\pm0.12$ & 2.2 \\
$\mathcal{B}(B_c\to D_s^*\tau^+\tau^-)$, full $q^2$ & $3.39\pm0.41$ & $3.92\pm0.41$ & $1.76\pm0.09$ & 2.2 \\
$\mathcal{B}(B_c\to D_s^*\tau^+\tau^-)_{[15,\,q^2_{\max}]}$ & $2.14\pm0.26$ & $2.00\pm0.22$ & $0.97\pm0.05$ & 2.2 \\

%% file: tables/ang.tex
$\langle F_L\rangle_{[1.1,6]}$ & $0.535\pm0.057$ & $0.814\pm0.013$ & $0.674\pm0.004$ & 0.279 \\
$\langle A_{FB}\rangle_{[1.1,6]}$ & $-0.186\pm0.029$ & $-0.030\pm0.012$ & $-0.033\pm0.010$ & 0.156 \\
$\langle P_1\rangle_{[1.1,6]}$ & $-0.042\pm0.078$ & $-0.283\pm0.060$ & $-0.289\pm0.010$ & 0.247 \\
$\langle P_2\rangle_{[1.1,6]}$ & $-0.267\pm0.037$ & $-0.108\pm0.045$ & $-0.069\pm0.021$ & 0.198 \\
$\langle P_4'\rangle_{[1.1,6]}$ & $0.835\pm0.045$ & $0.846\pm0.052$ & $0.856\pm0.020$ & 0.021 \\
$\langle P_5'\rangle_{[1.1,6]}$ & $-0.771\pm0.057$ & $-0.459\pm0.060$ & $-0.407\pm0.020$ & 0.363 \\
$q_0^2$ [GeV$^2$] & $2.69\pm0.17$ & $3.14\pm0.19$ & $3.32\pm0.10$ & 0.63 \\
$\langle F_L\rangle_{[15,q^2_{\max}]}$ & $0.303\pm0.007$ & $0.353\pm0.004$ & $0.332\pm0.000$ & 0.050 \\
$\langle A_{FB}\rangle_{[15,q^2_{\max}]}$ & $-0.358\pm0.023$ & $-0.253\pm0.017$ & $-0.251\pm0.001$ & 0.107 \\
$\langle P_1\rangle_{[15,q^2_{\max}]}$ & $-0.696\pm0.040$ & $-0.835\pm0.023$ & $-0.846\pm0.000$ & 0.150 \\
$\langle P_2\rangle_{[15,q^2_{\max}]}$ & $-0.342\pm0.018$ & $-0.261\pm0.017$ & $-0.251\pm0.001$ & 0.092 \\
$\langle P_4'\rangle_{[15,q^2_{\max}]}$ & $1.302\pm0.016$ & $1.353\pm0.009$ & $1.359\pm0.000$ & 0.056 \\
$\langle P_5'\rangle_{[15,q^2_{\max}]}$ & $-0.528\pm0.035$ & $-0.390\pm0.027$ & $-0.372\pm0.001$ & 0.156 \\
$\langle F_L^{\tau}\rangle_{[15,q^2_{\max}]}$ & $0.322\pm0.006$ & $0.409\pm0.006$ & $0.370\pm0.001$ & 0.086 \\
$\langle A_{FB}^{\tau}\rangle_{[15,q^2_{\max}]}$ & $-0.215\pm0.015$ & $-0.138\pm0.010$ & $-0.149\pm0.002$ & 0.077 \\
$R^{\tau\mu}_{D_s^*}$ & $0.342\pm0.006$ & $0.371\pm0.005$ & $0.343\pm0.005$ & 0.029 \\
$R_{\rm low/high}^{\mu}$ & $0.150\pm0.014$ & $2.087\pm0.102$ & $1.021\pm0.034$ & 1.937 \\

%% file: tables/summary.tex
$\mathcal{B}^{\mu}_{[1.1,6]}$ & $[0.94,\,11.25]$ & $\pm103\%$ & $\pm12\%$ & $-17\%$ & $-23\%$ & $-22\%$ & $0.2$ \\
$\mathcal{B}^{\mu}_{[15,q^2_{\max}]}$ & $[2.82,\,6.25]$ & $\pm36\%$ & $\pm9\%$ & $-23\%$ & $-24\%$ & $-29\%$ & $0.8$ \\
$\mathcal{B}^{\tau}_{[15,q^2_{\max}]}$ & $[0.97,\,2.14]$ & $\pm34\%$ & $\pm9\%$ & $-42\%$ & $-24\%$ & $-53\%$ & $1.5$ \\
$R^{\mu}_{\rm low/high}$ & $[0.15,\,2.09]$ & $\pm89\%$ & $\pm6\%$ & $+8\%$ & $+1\%$ & $+10\%$ & $0.1$ \\
$\langle F_L\rangle_{[1.1,6]}$ & $[0.535,\,0.814]$ & $\pm0.139$ & $\pm0.025$ & $-0.049$ & $-0.006$ & $-0.079$ & $0.6$ \\
$\langle A_{FB}\rangle_{[1.1,6]}$ & $[-0.186,\,-0.030]$ & $\pm0.078$ & $\pm0.017$ & $+0.113$ & $+0.040$ & $+0.082$ & $1.4$ \\
$\langle P_2\rangle_{[1.1,6]}$ & $[-0.267,\,-0.069]$ & $\pm0.099$ & $\pm0.034$ & $+0.218$ & $+0.085$ & $+0.164$ & $2.1$ \\
$q_0^2$ [GeV$^2$] & $[2.69,\,3.32]$ & $\pm0.316$ & $\pm0.154$ & $+1.062$ & $+0.382$ & $+0.739$ & $3.0$ \\
$\langle P_5'\rangle_{[1.1,6]}$ & $[-0.771,\,-0.407]$ & $\pm0.182$ & $\pm0.046$ & $+0.286$ & $+0.082$ & $+0.175$ & $1.5$ \\
$\langle P_4'\rangle_{[1.1,6]}$ & $[0.835,\,0.856]$ & $\pm0.010$ & $\pm0.039$ & $-0.053$ & $-0.073$ & $-0.059$ & $1.8$ \\
$\langle F_L\rangle_{[15,q^2_{\max}]}$ & $[0.303,\,0.353]$ & $\pm0.025$ & $\pm0.004$ & $0.000$ & $+0.001$ & $-0.011$ & $0.4$ \\
$\langle P_1\rangle_{[15,q^2_{\max}]}$ & $[-0.846,\,-0.696]$ & $\pm0.075$ & $\pm0.021$ & $+0.001$ & $-0.001$ & $+0.080$ & $1.0$ \\
$\langle P_4'\rangle_{[15,q^2_{\max}]}$ & $[1.302,\,1.359]$ & $\pm0.028$ & $\pm0.008$ & $0.000$ & $0.000$ & $-0.030$ & $1.0$ \\
$\langle P_5'\rangle_{[15,q^2_{\max}]}$ & $[-0.528,\,-0.372]$ & $\pm0.078$ & $\pm0.021$ & $+0.052$ & $+0.003$ & $-0.033$ & $0.6$ \\
$\langle F_L^{\tau}\rangle_{[15,q^2_{\max}]}$ & $[0.322,\,0.409]$ & $\pm0.043$ & $\pm0.005$ & $+0.026$ & $+0.002$ & $+0.014$ & $0.6$ \\
$\langle A^{\tau}_{FB}\rangle_{[15,q^2_{\max}]}$ & $[-0.215,\,-0.138]$ & $\pm0.039$ & $\pm0.009$ & $-0.027$ & $-0.001$ & $-0.101$ & $2.6$ \\
$R^{\tau\mu}_{D_s^*}$ & $[0.34,\,0.37]$ & $\pm4\%$ & $\pm1\%$ & $-24\%$ & $-1\%$ & $-34\%$ & $7.7$ \\

%% file: tables/wa.tex
$10^8\mathcal{B}(\mu^+\mu^-)$, full $q^2$ & $42.45\pm14.17\;[20.71]$ & $68.47\pm12.98\;[51.18]$ & $38.91\pm13.98\;[19.14]$ \\
$10^8\mathcal{B}^{\mu}_{[1.1,6]}$ & $3.31\pm1.91\;[0.94]$ & $10.02\pm1.36\;[11.25]$ & $4.49\pm1.76\;[2.88]$ \\
$10^8\mathcal{B}^{\mu}_{[15,q^2_{\max}]}$ & $9.31\pm1.61\;[6.25]$ & $8.40\pm1.54\;[5.39]$ & $5.10\pm1.14\;[2.82]$ \\
$10^8\mathcal{B}(\tau^+\tau^-)$, full $q^2$ & $7.91\pm1.88\;[3.39]$ & $8.71\pm1.93\;[3.92]$ & $5.45\pm1.58\;[1.76]$ \\
$10^8\mathcal{B}^{\tau}_{[15,q^2_{\max}]}$ & $4.05\pm0.93\;[2.14]$ & $3.88\pm0.89\;[2.00]$ & $2.39\pm0.71\;[0.97]$ \\
$R^{\mu}_{\rm low/high}$ & $0.36\pm0.14\;[0.15]$ & $1.19\pm0.16\;[2.09]$ & $0.88\pm0.12\;[1.02]$ \\
$R^{\tau\mu}_{D_s^*}$ & $0.435\pm0.029\;[0.342]$ & $0.461\pm0.027\;[0.371]$ & $0.468\pm0.035\;[0.343]$ \\
$\langle F_L\rangle_{[1.1,6]}$ & $0.336\pm0.026\;[0.535]$ & $0.600\pm0.085\;[0.814]$ & $0.336\pm0.051\;[0.674]$ \\
$\langle A_{FB}\rangle_{[1.1,6]}$ & $0.231\pm0.039\;[-0.186]$ & $0.173\pm0.055\;[-0.030]$ & $0.288\pm0.038\;[-0.033]$ \\
$\langle P_5'\rangle_{[1.1,6]}$ & $0.570\pm0.121\;[-0.771]$ & $0.353\pm0.205\;[-0.459]$ & $0.697\pm0.150\;[-0.407]$ \\
$\langle F_L\rangle_{[15,q^2_{\max}]}$ & $0.317\pm0.007\;[0.303]$ & $0.358\pm0.003\;[0.353]$ & $0.345\pm0.004\;[0.332]$ \\
$\langle A_{FB}\rangle_{[15,q^2_{\max}]}$ & $-0.326\pm0.024\;[-0.358]$ & $-0.236\pm0.017\;[-0.253]$ & $-0.227\pm0.015\;[-0.251]$ \\
$\langle P_5'\rangle_{[15,q^2_{\max}]}$ & $-0.483\pm0.035\;[-0.528]$ & $-0.363\pm0.026\;[-0.390]$ & $-0.338\pm0.021\;[-0.372]$ \\
$\langle F_L^{\tau}\rangle_{[15,q^2_{\max}]}$ & $0.333\pm0.006\;[0.322]$ & $0.389\pm0.006\;[0.409]$ & $0.363\pm0.001\;[0.370]$ \\
$\langle A_{FB}^{\tau}\rangle_{[15,q^2_{\max}]}$ & $-0.153\pm0.021\;[-0.215]$ & $-0.103\pm0.012\;[-0.138]$ & $-0.097\pm0.015\;[-0.149]$ \\

%% file: tables/wa_summary.tex
$\mathcal{B}^{\mu}_{[1.1,6]}$ & $[3.31,\,10.02]$ & $\pm56\%$ & $\pm37\%$ & $+11\%$ & $-5\%$ & $+11\%$ & $0.2$ \\
$\mathcal{B}^{\mu}_{[15,q^2_{\max}]}$ & $[5.10,\,9.31]$ & $\pm28\%$ & $\pm19\%$ & $-23\%$ & $-19\%$ & $-31\%$ & $0.9$ \\
$\mathcal{B}^{\tau}_{[15,q^2_{\max}]}$ & $[2.39,\,4.05]$ & $\pm24\%$ & $\pm25\%$ & $-33\%$ & $-17\%$ & $-43\%$ & $1.2$ \\
$R^{\mu}_{\rm low/high}$ & $[0.36,\,1.19]$ & $\pm52\%$ & $\pm23\%$ & $+45\%$ & $+16\%$ & $+62\%$ & $1.1$ \\
$\langle F_L\rangle_{[1.1,6]}$ & $[0.336,\,0.600]$ & $\pm0.132$ & $\pm0.054$ & $-0.024$ & $-0.031$ & $-0.006$ & $0.2$ \\
$\langle A_{FB}\rangle_{[1.1,6]}$ & $[0.173,\,0.288]$ & $\pm0.057$ & $\pm0.044$ & $+0.030$ & $+0.007$ & $+0.016$ & $0.4$ \\
$\langle P_2\rangle_{[1.1,6]}$ & $[0.236,\,0.293]$ & $\pm0.029$ & $\pm0.043$ & $+0.025$ & $-0.004$ & $+0.016$ & $0.5$ \\
$\langle P_5'\rangle_{[1.1,6]}$ & $[0.353,\,0.697]$ & $\pm0.172$ & $\pm0.159$ & $+0.115$ & $+0.040$ & $+0.060$ & $0.5$ \\
$\langle F_L\rangle_{[15,q^2_{\max}]}$ & $[0.317,\,0.358]$ & $\pm0.021$ & $\pm0.005$ & $+0.001$ & $+0.002$ & $-0.009$ & $0.4$ \\
$\langle A_{FB}\rangle_{[15,q^2_{\max}]}$ & $[-0.326,\,-0.227]$ & $\pm0.050$ & $\pm0.018$ & $-0.003$ & $+0.006$ & $-0.054$ & $1.0$ \\
$\langle P_5'\rangle_{[15,q^2_{\max}]}$ & $[-0.483,\,-0.338]$ & $\pm0.072$ & $\pm0.028$ & $-0.007$ & $+0.008$ & $-0.086$ & $1.1$ \\
$\langle F_L^{\tau}\rangle_{[15,q^2_{\max}]}$ & $[0.333,\,0.389]$ & $\pm0.028$ & $\pm0.004$ & $+0.012$ & $+0.001$ & $+0.002$ & $0.4$ \\
$\langle A^{\tau}_{FB}\rangle_{[15,q^2_{\max}]}$ & $[-0.153,\,-0.097]$ & $\pm0.028$ & $\pm0.016$ & $-0.018$ & $+0.005$ & $-0.055$ & $1.7$ \\
$R^{\tau\mu}_{D_s^*}$ & $[0.44,\,0.47]$ & $\pm4\%$ & $\pm7\%$ & $-12\%$ & $+2\%$ & $-18\%$ & $2.3$ \\

%% file: tables/np.tex
$10^8\mathcal{B}^{\mu}_{[1.1,6]}$ & SM & $0.94\pm0.17$ & $11.25\pm1.49$ & $2.88\pm0.15$ \\
 & $\delta C_9=-1.17$ & $0.78\pm0.12$ & $9.03\pm1.16$ & $2.43\pm0.12$ \\
 & $\delta C_9=-\delta C_{10}=-0.50$ & $0.72\pm0.13$ & $8.75\pm1.17$ & $2.24\pm0.12$ \\
 & $\delta C_9=-C_9'=-0.88$ & $0.77\pm0.11$ & $8.18\pm1.02$ & $2.26\pm0.11$ \\
\hline
$10^8\mathcal{B}^{\mu}_{[15,q^2_{\max}]}$ & SM & $6.25\pm0.70$ & $5.39\pm0.58$ & $2.82\pm0.12$ \\
 & $\delta C_9=-1.17$ & $4.81\pm0.53$ & $4.13\pm0.45$ & $2.18\pm0.10$ \\
 & $\delta C_9=-\delta C_{10}=-0.50$ & $4.78\pm0.55$ & $4.14\pm0.45$ & $2.15\pm0.10$ \\
 & $\delta C_9=-C_9'=-0.88$ & $4.50\pm0.46$ & $3.76\pm0.40$ & $1.99\pm0.09$ \\
\hline
$R^{\mu}_{\rm low/high}$ & SM & $0.15\pm0.01$ & $2.09\pm0.10$ & $1.02\pm0.03$ \\
 & $\delta C_9=-1.17$ & $0.16\pm0.01$ & $2.18\pm0.10$ & $1.12\pm0.03$ \\
 & $\delta C_9=-\delta C_{10}=-0.50$ & $0.15\pm0.01$ & $2.11\pm0.11$ & $1.04\pm0.04$ \\
 & $\delta C_9=-C_9'=-0.88$ & $0.17\pm0.01$ & $2.18\pm0.09$ & $1.14\pm0.03$ \\
\hline
$\langle F_L\rangle_{[1.1,6]}$ & SM & $0.535\pm0.057$ & $0.814\pm0.013$ & $0.674\pm0.004$ \\
 & $\delta C_9=-1.17$ & $0.491\pm0.054$ & $0.772\pm0.017$ & $0.612\pm0.006$ \\
 & $\delta C_9=-\delta C_{10}=-0.50$ & $0.533\pm0.059$ & $0.809\pm0.015$ & $0.662\pm0.006$ \\
 & $\delta C_9=-C_9'=-0.88$ & $0.448\pm0.055$ & $0.751\pm0.020$ & $0.587\pm0.005$ \\
\hline
$\langle A_{FB}\rangle_{[1.1,6]}$ & SM & $-0.186\pm0.029$ & $-0.030\pm0.012$ & $-0.033\pm0.010$ \\
 & $\delta C_9=-1.17$ & $-0.033\pm0.034$ & $0.038\pm0.015$ & $0.085\pm0.012$ \\
 & $\delta C_9=-\delta C_{10}=-0.50$ & $-0.137\pm0.029$ & $-0.005\pm0.015$ & $0.013\pm0.011$ \\
 & $\delta C_9=-C_9'=-0.88$ & $-0.082\pm0.034$ & $0.021\pm0.019$ & $0.058\pm0.013$ \\
\hline
$q_0^2$ & SM & $2.69\pm0.17$ & $3.14\pm0.19$ & $3.32\pm0.10$ \\
 & $\delta C_9=-1.17$ & $3.62\pm0.23$ & $4.23\pm0.25$ & $4.49\pm0.13$ \\
 & $\delta C_9=-\delta C_{10}=-0.50$ & $3.03\pm0.19$ & $3.53\pm0.23$ & $3.74\pm0.10$ \\
 & $\delta C_9=-C_9'=-0.88$ & $3.34\pm0.21$ & $3.90\pm0.26$ & $4.14\pm0.11$ \\
\hline
$\langle P_5'\rangle_{[1.1,6]}$ & SM & $-0.771\pm0.057$ & $-0.459\pm0.060$ & $-0.407\pm0.020$ \\
 & $\delta C_9=-1.17$ & $-0.482\pm0.070$ & $-0.187\pm0.064$ & $-0.111\pm0.028$ \\
 & $\delta C_9=-\delta C_{10}=-0.50$ & $-0.708\pm0.059$ & $-0.373\pm0.072$ & $-0.309\pm0.023$ \\
 & $\delta C_9=-C_9'=-0.88$ & $-0.607\pm0.071$ & $-0.292\pm0.074$ & $-0.212\pm0.029$ \\
\hline
$\langle P_5'\rangle_{[15,q^2_{\max}]}$ & SM & $-0.528\pm0.035$ & $-0.390\pm0.027$ & $-0.372\pm0.001$ \\
 & $\delta C_9=-1.17$ & $-0.469\pm0.030$ & $-0.344\pm0.026$ & $-0.319\pm0.004$ \\
 & $\delta C_9=-\delta C_{10}=-0.50$ & $-0.526\pm0.035$ & $-0.385\pm0.029$ & $-0.367\pm0.002$ \\
 & $\delta C_9=-C_9'=-0.88$ & $-0.566\pm0.033$ & $-0.426\pm0.030$ & $-0.395\pm0.004$ \\
\hline
$R^{\tau\mu}_{D_s^*}$ & SM & $0.342\pm0.006$ & $0.371\pm0.005$ & $0.343\pm0.005$ \\
 & $\delta C_9=-1.17$ & $0.253\pm0.007$ & $0.290\pm0.007$ & $0.256\pm0.006$ \\
 & $\delta C_9=-\delta C_{10}=-0.50$ & $0.337\pm0.007$ & $0.368\pm0.006$ & $0.337\pm0.006$ \\
 & $\delta C_9=-C_9'=-0.88$ & $0.226\pm0.007$ & $0.256\pm0.008$ & $0.220\pm0.006$ \\